\documentclass[acmlarge,nonacm]{acmart}

\usepackage{listings}
\lstdefinestyle{firru}{
  basicstyle=\ttfamily\scriptsize, columns=fullflexible,
  keepspaces=true, breaklines=true, frame=none, aboveskip=2pt, belowskip=2pt,
}
\usepackage{array}  %

\newcommand{\firru}{\texttt{firru}}
\newcommand{\firrugloss}{\texttt{firru}
  (\textbf{FIR}ewall \textbf{RU}les)}

\acmJournal{DTRAP}
\setcopyright{none}        %
\begin{document}

\title{firru: A Continuous Pipeline for Making Firewall Policy Meet Practice}

\author{Pekka Pietik\"ainen}
\email{pekka.pietikainen@oulu.fi}

\affiliation{%
  \department{Oulu University Secure Programming Group (OUSPG)}
  \institution{University of Oulu}
  \city{Oulu}
  \country{Finland}}

\begin{abstract}
Firewall policy in mature environments is aspirational. It is written from
intent, deployed partially, and left to drift. This paper presents a pipeline
that derives policy from the state of the hosts. Listening sockets from every
host, containers included, are annotated with their owning process and
synthesized into vendor-neutral policy, which observed traffic tightens.
Matching a candidate against the same traffic shows before deployment what it
would block, and matching the committed policy against red-team activity
measures where intent met practice. The policy compiles into per-term BPF
detectors and into test cases that probe it, the latter not evaluated here. In Locked
Shields 2026, with 210 hosts, the network
blocked 68\% of the red-team attacker--service pairs that the committed policy
denied on a listening service every time they were tried (736 of 1{,}089),
centralized firewall included. Inside a zone, the host firewall alone blocked
26 of 79 denied pairs from internal sources. The management heuristic denied
71\% of the pairs, and no denied pair that was admitted traces to a term the
pipeline derived. Review, not generation, was the bottleneck: operators
adopted 52 of 232 tightening proposals. Stock-image baselines, added since,
shrink what is left to review.
\end{abstract}



\maketitle

\section{Introduction}
\label{sec:intro}

Building a firewall policy for a large network from scratch requires a
detailed understanding of the network, its services, and the legitimate
sources of traffic to them. In an enterprise this understanding accrues
over time. In a live-fire cyber defense exercise it is not available. The
blue team is handed documentation that may not match the network and must
defend an unfamiliar environment already under attack, by a red team that
knows the systems and has pre-planted backdoors on them.

The scenario is extreme but not artificial. Incident responders enter
unfamiliar networks, companies absorb the networks of firms they acquire,
and administrators inherit infrastructure. In each case the hosts outnumber
the people responsible for their policy, intent must be recovered from the
systems themselves, and time is short. The conventional workflow of writing policy from intent,
deploying it, and auditing periodically~\cite{wool2004quantitative}
assumes a ratio of attention to infrastructure that these situations do
not offer. Even where that ratio is nominally met, expert attention is the
resource security operations can least afford to spend on routine work, as
the recurring evidence on analyst overload and burnout
attests~\cite{sundaramurthy2015burnout, alahmadi2022falsepositives}.

Existing tooling concentrates on the analysis direction: given a rule
set, find conflicts and shadowed rules~\cite{yuan2006fireman,
fisler2005margrave}, and verify reachability properties~\cite{fogel2015batfish,
al2011configchecker}. Inference approaches that work from traffic
logs~\cite{golnabi2006mining, abedin2010trafficmining} derive rules from
observed connections, conflating \emph{observed} with \emph{permitted}.
Policy-as-code compilers~\cite{aerleon, capirca} make the policy a
reviewable software artifact but require the policy to be written first.
Specification mining recovers the reachability policy a network's device
configurations already enforce~\cite{birkner2020config2spec}, again from the
configuration, whereas \firrugloss{} recovers intended policy from observed
state, where no trusted configuration exists. None of these approaches answers the question: \emph{what should the policy be for
these hosts and centralized firewalls, and which decisions need a human?}

This paper presents \firru{}, a pipeline for inferring, generating, and
validating firewall policy from the network's own observable state. It is
organized around one comparison: the observed state of the network set
against the policy intended for it, where each gap is both a finding and a
unit of operator work. A gap may be a listener with no rule that admits it,
a rule with no traffic that needs it, or an enforced boundary that was
bypassed. The authoritative source is the set of listening sockets. A
listening socket is a deliberate act by the system, present whether or not
anyone has connected yet, and it poses the question policy must answer: from
which sources should the service be reachable? The union of every listening socket across every host is the
environment's \emph{network attack surface}, which \firru{} measures and acts
on. Fixing a misconfigured bind address removes a listener from the surface,
and a source restriction narrows who can reach the remainder.

Of the at least six senses of \emph{attack surface} in the
literature~\cite{theisen2018definitions}, this paper uses the enumerative one
Howard introduced, whose attack features begin with open
sockets~\cite{howard2003reducing}, taken at network granularity. What an
exposed service does behind its open port is a larger problem,
which reducing reachability bounds but does not solve.

One commitment governs the design, elaborated as five principles in
Section~\ref{sec:principles}. Each artifact the pipeline produces is both
machine input for the next stage and a human-reviewable document, kept as
deterministic, normalized plain text under version control. Operator work
therefore happens on the \emph{diff}. A new service, a source restriction
going stale, and a proposal diverging from the reviewed policy each appear
as a textual difference that can be reviewed in seconds and traced to a
decision. Against the network itself, the finding is a rule that did not
fire. The contributions are the following.
\begin{itemize}
\item \emph{A rule before the first flow.} Synthesis from listening sockets,
each annotated with its process and executable, containers included through
a namespace sweep, gives every service a reviewable term before anyone
connects to it. In the exercise 1,415 of 2,048 services under policy drew no
flow in twelve hours of full capture, so a traffic-derived method would not
have known they existed (Sections~\ref{sec:pipeline} and~\ref{sec:proposals}).
\item \emph{A review queue sized for people.} Diffed against a stock
install, the inventory leaves five to six listeners per host for review.
Traffic tightening proposes source restrictions with blocked-flow previews,
and a term no flow matched becomes a logged deny, never a deletion
(Sections~\ref{sec:tighten} and~\ref{sec:baselines}).
\item \emph{Enforcement checked from traffic, without the device.}
Conformance matching classifies every flow against the policy text alone. It
previews blocks before deployment, as commercial platforms also do, and
measures enforcement afterwards for deployed and never-deployed policies
alike. Its live form compiles each term into a BPF/Arkime detector for the
answering SYN-ACK of a bypass, naming the firewall layer that likely failed.
On a replayed slice it caught 236 of 250 denied pairs that were admitted.
The policy also compiles into nmap test cases, which check from a chosen
source that the policy's closed ports are closed and its open ports open,
not evaluated here (Sections~\ref{sec:validate} and~\ref{sec:attacks}).
\item \emph{The exercise as replayable evidence.} Every policy state is a
dated commit, so the policy in force at any past instant can be matched
against its own traffic, and adoption latency, tightening latency, and the
attack surface over time become measurable (Section~\ref{sec:eval}).
\item \emph{Enforcement measured against a known adversary.} In Locked
Shields 2026, whose red-team activity is labeled in the capture, the network
blocked 67.6\% of the red-team pairs that the committed policy denied on a
live service (736 of 1{,}089), and the host firewall alone held 26 of 79 denied pairs from
internal sources inside zones. No admitted denied pair traces to a term the pipeline derived. The
failures lie between a committed artifact and a running device, where
the next deployment should watch (Sections~\ref{sec:eval}
and~\ref{sec:discussion}).
\end{itemize}

Section~\ref{sec:related} places the work among policy analysis, rule
inference, and policy as code. Section~\ref{sec:principles} states the
design principles and Section~\ref{sec:pipeline} the pipeline that
implements them, stage by stage. Section~\ref{sec:eval} follows the exercise
in the order it ran: the records the evaluation rests on, the attack surface
and the policy proposed and adopted during familiarization, the live-fire
attacks against that policy, and what the disagreements between policy and
practice show. Section~\ref{sec:discussion} discusses the limits, the records
the exercise did not keep, and the stock-image baselines measured afterward.
Section~\ref{sec:aitools} states how AI tools were used, and
Section~\ref{sec:conclusion} concludes.

\section{Related Work}
\label{sec:related}

\subsection{Policy analysis and verification}
The line begins with Fang and its successor, the Lumeta Firewall Analyzer,
which reverse-engineer what a deployed configuration in fact
permits~\cite{mayer2005offline}. Later tools sharpen the analysis:
Margrave~\cite{fisler2005margrave} checks policies against stated properties
and computes change impact, FIREMAN~\cite{yuan2006fireman} finds shadowing and
conflicts by symbolic analysis, ConfigChecker~\cite{al2011configchecker}
extends this across multi-device topologies, and
Batfish~\cite{fogel2015batfish} verifies reachability over a formal model
built from vendor configurations. All take the rule set as authoritative input
and ask whether it is internally consistent or satisfies invariants. Whether
it corresponds to what is running on the hosts it governs, or is enforced at
all, is outside their scope. The
validation layer presented here (Section~\ref{sec:validate}) answers the
enforcement question from traffic alone, with no access to device state.

\label{sec:driftrelated}
Intent-based networking treats \emph{intent drift}, between a declared
intent and telemetry from the running network, as a named
problem~\cite{muonagor2024intentdrift}. Haikal et
al.~\cite{haikal2026bridging} bring it to firewall traffic and, over a
honeynet's flow record, report a \emph{compliance paradox}: widening a
policy suppresses the violations a monitor counts while the drift from intent
stays unchanged. Theirs is a general drift metric. \firru{} derives the
checked policy from host state and attributes each violation to a firewall
layer, against adversarial ground truth.

\subsection{Firewall rule inference}
Rule inference has mostly mined already-deployed systems. Golnabi et al.~\cite{golnabi2006mining} mine firewall logs to generalize
and prune rules. Abedin et al.~\cite{abedin2010trafficmining} reconstruct
the \emph{effective} rule set (what a firewall is in fact doing)
from its traffic logs and compare it against the configured rules to
surface anomalies and implementation defects. Tongaonkar et
al.~\cite{tongaonkar2007inferring} recover higher-level policy structure
from existing low-level rule sets. Among commercial microsegmentation platforms, Illumio's Policy
Generator recommends label-based rules from \emph{network traffic},
proposing rules for detected connections that current policy does not yet
allow, and on Windows it suggests process- and service-based rules for
them~\cite[pp.~156--157]{illumio2026securitypolicy}. Cisco Secure Workload's automatic
policy discovery, formerly Application Dependency Mapping, clusters
workloads and generates policies from observed flows by default, and may
also consider the processes running on them. An agent option puts a
service's whole designated port range in its policy instead of only the
ports seen in traffic~\cite{cisco2025policylifecycle}, and the agents report
open, unused ports as attack surface~\cite{cisco2026datasheet}. In both
products' public documentation, host data shapes grouping and review, but the rules come from flow
data, so a service nobody has connected to yet would get no rule. Both keep policy versions an operator can
compare~\cite{illumio2026securitypolicy,cisco2025policylifecycle}, and Cisco's live
policy analysis flags \emph{escaped} flows, which the network allowed but the
policy denies, much as Section~\ref{sec:validate} does. Previewing a policy
against traffic before enforcing it is also established: Calico's staged
policies~\cite{calico2026staged}, Illumio's draft
view~\cite[p.~12]{illumio2026securitypolicy}, and Cisco's policy experiments, which
reanalyze past flows against a chosen policy
version~\cite{cisco2025policylifecycle}. None publishes an
evaluation against adversarial ground truth. What \firru{} adds is narrower
and evaluated: a listening socket alone, with no observed traffic, produces a
term, and produces it deterministically.

Allowing what is listening and dropping the rest is also everyday host
practice, but the operator chooses what to open. firewalld and ufw open
named services from definitions that packages ship, and only when an
operator enables them~\cite{firewalld2025services,ubuntu2026ufw}.
Kubernetes policy advisors such as Inspektor Gadget generate network
policy from recorded traffic~\cite{inspektorgadget2025advise}, so they
share the traffic miners' blind spot. Kubesonde~\cite{bufalino2023kubesonde}
comes closest to sockets: it reads the open ports in each pod's network
namespace and probes which of them other pods can reach. Of 200 packaged
applications, 61\% had a mismatch between declared and used ports, and none
restricted outbound connections to the Internet. It reports such mismatches but derives no
policy from them.

Sockets appear in the patent literature. One patent sends a rule change to
a central firewall when a kernel hook sees a bind, but only for
administrator-predefined ports~\cite{ibm2013socketbind}. Another flags a
sandboxed bind on a port that standards do not assign to the expected
program, by port number alone~\cite{fireeye2015backdoor}. \firru{} observes intent instead of
requiring it declared, produces a reviewable artifact, and diffs it against a
measured stock install.

A second line synthesizes configurations from \emph{stated intent}.
VEREFOO~\cite{bringhenti2023automated} casts firewall placement and rule
generation as a MaxSMT problem, producing formally correct configurations
from declared requirements, which it presumes known and stable. Like the bind-hook
patent, it needs the operator to state what should be allowed, which
\firru{} derives from observed state.

A third line derives policy from the application's own artifacts.
AutoArmor~\cite{li2021autoarmor} from a microservice's source,
AutoSeg~\cite{chen2025autoseg} from its container configuration and
command-line arguments, Macroscope~\cite{popa2009macroscope} a decade earlier
from the connection table joined with packet traces, its authors naming
server-side traces as future work. All three read the caller's side, and the
two that read declarations trust them; AutoSeg assumes the services are
correctly configured and deployed. A configuration file names the port an
operator intended, while the process binds whatever remains after defaults,
command-line overrides, environment substitution, and container port
mapping. AutoSeg's own numbers show the declaration failing both ways: two of
its 61 projects had service addresses that were not configurable at all, and
its authors trace part of its 6.2\% over-permission to services configured
with dependencies they did not need. An exercise grants neither assumption
(Section~\ref{sec:eval}), its services misconfigured by construction and
some backdoored. Listening sockets survive both, and are measurable in one
way across languages, source availability, and configuration formats.

Traffic-derived inference conflates legitimate traffic with permitted
traffic. A service nobody has connected to yet gets no rule, and an exploited
service generates flows the miner records as legitimate. \firru{} therefore
takes the listening sockets, the system's own declaration of what it will
accept, as its authoritative source, and uses traffic only afterward to
tighten. The socket is a stronger basis than the flow but fallible
(Section~\ref{sec:discussion}).

\subsection{Policy as code}
\label{sec:policyascode}
Capirca~\cite{capirca} and its maintained fork Aerleon~\cite{aerleon}
express policy in a vendor-neutral form compiled to device-specific rule
sets, making policy diffable, reviewable, and versionable. \firru{}
adopts the Aerleon model as its policy representation and compilation
backend. The model has three parts.
\emph{Network definitions} map a symbolic token to a set of addresses,
nestable so a token can be defined as a union of others, with a host
simply a network token with a single member. \emph{Service definitions}
map a token to a port/protocol pair. A \emph{policy} is a list of filters, each compiled to
one target platform (nftables, PaloAlto, \ldots); a filter holds an
ordered list of \emph{terms}. A term is the unit of rule, made of a name, a
\texttt{source-address}, a \texttt{destination-address}, a
\texttt{destination-port}, a \texttt{protocol}, and an \texttt{action}
(accept or deny), with the address and port fields written as tokens
instead of literals. The entire policy, definitions and filters alike,
is plain-text YAML. \firru{} adds one small extension to the schema: a
per-file metadata block naming the host and its zone, which the zone
merge (Section~\ref{sec:pipeline}) reads to group hosts.

Hyron~\cite{hyron} automates the delivery around this model, compiling a
hand-authored YAML rulebook and pushing it to devices through CI/CD in
seconds, but a human still writes the policy. Table~\ref{tab:related}
compares these lines of work on the four properties the pipeline combines.

\begin{table}[tp]
\caption{Approaches to firewall policy, compared on the properties \firru{}
combines, as described in the cited work. A dash means the cited work does
not describe the property.}
\label{tab:related}
\small
\begin{tabular}{@{}>{\raggedright\arraybackslash}p{0.25\linewidth}>{\raggedright\arraybackslash}p{0.22\linewidth}>{\raggedright\arraybackslash}p{0.13\linewidth}>{\raggedright\arraybackslash}p{0.14\linewidth}>{\raggedright\arraybackslash}p{0.16\linewidth}@{}}
\toprule
Approach & Policy subject from & Rule before\newline first flow & Reviewable artifact & Enforcement\newline vs.\ traffic \\
\midrule
Log and traffic mining~\cite{golnabi2006mining,abedin2010trafficmining} &
  a deployed firewall's logs & no & --- & effective vs.\ configured rules~\cite{abedin2010trafficmining} \\
Commercial policy generators~\cite{illumio2026securitypolicy,cisco2025policylifecycle} &
  observed flows (processes group workloads) & partly (Cisco) & versioned in the product & live policy analysis (Cisco) \\
Socket-bind patent~\cite{ibm2013socketbind} &
  socket bind, fixed ports & fixed ports only & no & --- \\
Intent synthesis (VEREFOO)~\cite{bringhenti2023automated} &
  stated requirements & yes & --- & correct by construction \\
Artifact analysis (AutoArmor, AutoSeg)~\cite{li2021autoarmor,chen2025autoseg} &
  source or configuration & yes & --- & --- \\
Policy as code (Aerleon, Hyron)~\cite{aerleon,hyron} &
  the author & yes, by hand & yes & --- \\
\firru{} &
  listening sockets & yes & yes & yes (Section~\ref{sec:validate}) \\
\bottomrule
\end{tabular}
\end{table}

No system I found goes from host socket state to a reviewable policy
artifact and uses traffic afterward only as tightening evidence, and each
existing approach derives policy for a single enforcement layer. In \firru{} the zone policy is
a merge of the host policies, so a violation is attributed to the layer that
should have stopped it.

\section{Design Principles}
\label{sec:principles}

The pipeline is a set of small command-line tools connected by files. The
design lives in the file formats and follows five principles.

\paragraph{P1: Observed state is authoritative; traffic is evidence.}
The set of listening sockets defines what policy must decide about.
Traffic informs how each decision is made (which sources are
legitimate) but never introduces or removes a policy subject.

\paragraph{P2: Every artifact is deterministic, normalized plain text.}
Collection output is sorted and stripped of identifiers that churn
without meaning (PIDs, timestamps), so that two runs over an unchanged
system are byte-identical and any textual difference between runs is a
real change in system state.

\paragraph{P3: Every artifact serves two audiences.}
Each stage's output is the next stage's machine-readable input
\emph{and} a document a human can review without tooling: annotated
listener inventories, proposed policy in commented YAML, blocked-flow
previews, log-drop candidate lists. There are no opaque intermediate
databases, and the working directory is the pipeline state. Each stage can
be done by hand with \texttt{ss}, \texttt{sed}, and git, less reliably.

\paragraph{P4: Git is the review substrate.}
All artifacts live in version control. The diff between two collection
runs is the change in the network's behavior. The diff between a
generated proposal and the authoritative policy is the gap between
current system state and the last human review. Review, approval,
timestamp, and operator identity are recorded in the commit history. Under
time compression this property matters most, because the operator reviews
deltas and never absolute states.

\paragraph{P5: Generators propose; humans commit.}
No generator overwrites a human-edited file. Synthesized and tightened
policies are written to a proposal tree, and adoption into the authoritative
tree is an explicit act. Where a tool could delete, as for a term no
flow matched, it proposes a logged deny with the evidence attached. The authoritative
policy is therefore always the record of human decisions, and regeneration
cannot silently discard them.

\section{The Pipeline}
\label{sec:pipeline}

\begin{figure*}[t]
\centering
\includegraphics[width=\linewidth]{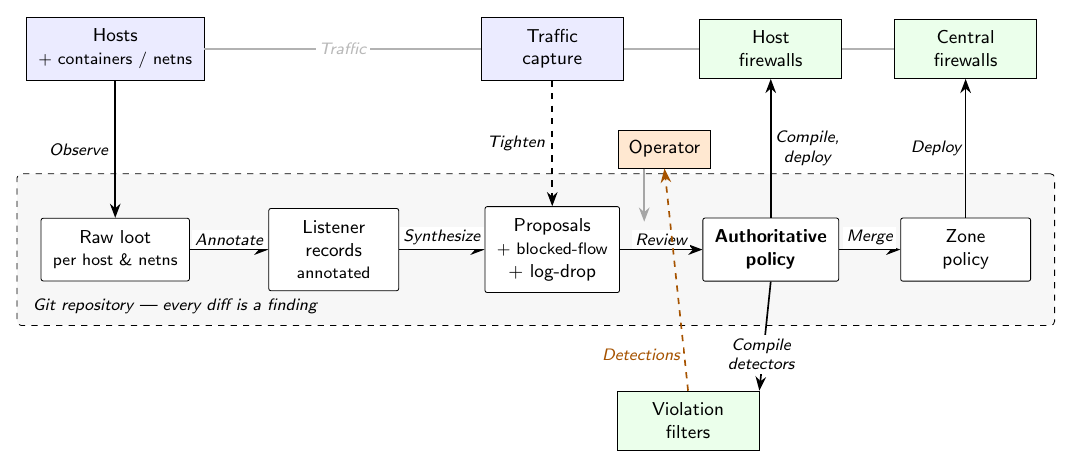}
\caption{The pipeline. Boxes in the dashed \emph{git repository} band are
version-controlled plain-text artifacts, and the labeled arrows are the tools
between them. Detections from the violation filters return to the operator's
review gate.}
\label{fig:pipeline}
\Description{A pipeline diagram. Across the top, four network boxes (hosts
with containers and namespaces, traffic capture, host firewalls, and central
firewalls) are linked by a passive traffic tap. Below, inside a dashed box
labeled the git repository, five artifact boxes run left to right: raw loot,
listener records, proposals, authoritative policy, and zone policy, connected
by the actions observe, annotate, synthesize, review, and merge. Traffic
capture feeds tightening evidence down into the proposals; an operator sits
above the review gate between proposals and authoritative policy; the
authoritative policy compiles and deploys up into the host firewalls while the
merged zone policy deploys up into the central firewalls; and the
authoritative policy also compiles down into violation filters whose
detections feed back to the operator.}
\end{figure*}

The pipeline turns the listening-socket inventory of a network into
deployed, validated firewall policy through a sequence of stages, each
emitting a plain-text Aerleon artifact (Section~\ref{sec:policyascode}).
Figure~\ref{fig:pipeline} shows its overall shape. Throughout, ``tightening a term'' means
replacing its \texttt{source-address} token, initially the catch-all
\texttt{ANY}, with a narrower token or set of tokens; ``a host's policy''
is the file of terms whose destination is that host.
Figure~\ref{fig:example} shows the model instantiated for a two-host
zone, and the per-zone aggregation that the pipeline produces from it. The
stages below build toward this output and are described against it.

\begin{figure}[t]
\centering
\begin{minipage}[t]{0.49\linewidth}
\begin{lstlisting}
metadata:
  host: web1
  zone: NET_DMZ
filters:
- header:
    targets:
      nftables: mixed input DROP
  terms:       # loopback, icmp elided
  - name: allow-tcp-HTTPS
    protocol: tcp
    destination-port: HTTPS
    action: accept
    source-address: WORKSTATIONS
  - name: allow-tcp-SSH
    protocol: tcp
    destination-port: SSH
    action: accept
    source-address: NET_ADMIN
  - name: drop-ANY
    action: deny
\end{lstlisting}
\end{minipage}\hfill
\begin{minipage}[t]{0.49\linewidth}
\begin{lstlisting}
metadata:
  host: db1
  zone: NET_DMZ
filters:
- header:
    targets:
      nftables: mixed input DROP
  terms:       # loopback, icmp elided
  - name: allow-tcp-POSTGRES
    protocol: tcp
    destination-port: POSTGRES
    action: accept
    source-address: web1   # intra-zone
  - name: allow-tcp-SSH
    protocol: tcp
    destination-port: SSH
    action: accept
    source-address: NET_ADMIN
  - name: drop-ANY
    action: deny
\end{lstlisting}
\end{minipage}

\medskip
\makebox[\linewidth][l]{\ttfamily\scriptsize \# ===> merge-zones output: zone NET\_DMZ}\par\vspace{-0.4\baselineskip}
\begin{minipage}[t]{0.49\linewidth}
\begin{lstlisting}
# identical SSH terms merged, scoped
# to the hosts that shared it
- name: allow-tcp-SSH-shared
  protocol: tcp
  destination-port: SSH
  action: accept
  source-address: NET_ADMIN
  destination-address: db1 web1
- name: web1-allow-tcp-HTTPS
  protocol: tcp
  destination-port: HTTPS
  action: accept
  source-address: WORKSTATIONS
  destination-address: web1
\end{lstlisting}
\end{minipage}\hfill
\begin{minipage}[t]{0.49\linewidth}
\begin{lstlisting}
# intra-zone: host firewall owns it
- name: deny-ext-tcp-POSTGRES
  protocol: tcp
  destination-port: POSTGRES
  action: deny
  destination-address: db1
# rest of the zone, ordered last
- name: drop-ghost-hosts
  action: deny
  destination-address: NET_DMZ
# terminal rule
- name: log-drop-ANY
  action: drop
\end{lstlisting}
\end{minipage}
\caption{Two host policies (above) and the zone policy \texttt{merge-zones}
derives from them (below). The ghost-host rule, placed last, catches zone
addresses that belong to no host policy.}
\label{fig:example}
\Description{Three YAML listings: two per-host firewall policies and the
zone policy that merge-zones derives from them, showing the shared SSH
term merged once, an intra-zone Postgres term turned into an explicit
external deny, and a default-deny ghost-host rule placed after the allow
terms.}
\end{figure}

\subsection{Observe}\label{sec:observe}
A collection script, typically deployed over Ansible, gathers, per host, the
listening-socket table (\texttt{ss -tulnpe}, or a PowerShell collector on Windows hosts), the process-to-executable
mapping, and interface and route state. It then enumerates every distinct
network namespace under \texttt{/proc} and repeats the collection inside
each via \texttt{nsenter}, recording namespace labels and cgroup data for
container attribution. Kubernetes pods, Docker containers, and processes
isolated in namespaces for segmentation each appear as independent
listener inventories, without agents in the containers, modifications
to workloads, or reliance on an orchestrator API. A namespace is itself a
finding for deployment. Traffic to a namespace does not pass the host's
input filter, so its policy has to
go into the namespace, the container runtime's chains, or a Kubernetes network
policy, and deploying it always needs special handling. In the exercise
the Kubernetes network policies were written assisted by the namespace policies, and
a Docker container should be reachable only through its published ports.

\subsection{Annotate}
Raw output is normalized into one JSON record per listening socket, holding
protocol, port, bound address, process, executable path, namespace
attribution. An annotator resolves every address against the Aerleon
network definitions via longest-prefix match, attaching the most specific
token and its parent groups. Tokens too broad to be source restrictions
(\texttt{ANY}, RFC1918 aggregates) are never suggested.

The annotated inventory is useful in its own right, as an environment-wide
record of every listening service and its process. A configuration management database claims
to hold this record. Here it is derived from observation and refreshed by
re-running collection (P3).

\subsection{Synthesize}
\label{sec:synthesize}
Each annotated listener becomes an Aerleon term: protocol, destination
port, and the host token as destination address. The source is set to
\texttt{ANY}, which represents the state of knowledge at synthesis. The
pipeline knows what is listening, but not yet from where traffic
legitimately arrives. One exception applies. A small,
easily reviewed heuristics table encodes prior knowledge of two kinds: of
the environment, such as who administers a host, and general knowledge, such
as which protocols never leave the link. The defaults ship with the code as
\texttt{def/heuristics.py}: link-local sources for mDNS and LLMNR, and a
named drop term for SSDP. The exercise's site file added who may administer
a host: SSH, RDP, WinRM and AD Web Services from the zone's green-team hosts
and the team's own management hosts. It also restricted Windows service
groups (domain controller, domain member, clustering, NetBIOS) to the zone's
hosts, or to its domain controllers for replication and trusts.
The result is a complete, reviewable per-host
policy proposal. It already guarantees one thing, that a listener added to
the host after synthesis is denied by default, and the evaluation measures
this against listeners that appeared during the exercise
(Section~\ref{sec:newlisteners}). Some reported sockets are not services.
A UDP client socket bound for outbound queries, such as a stub resolver or an
NTP client, looks like a real listener, so synthesis emits a spurious term
for it, a removal candidate. In the exercise 31 of the 1,612 synthesized
accept terms (1.9\%) opened a DHCP client or a UDP socket on an ephemeral
port, and at most 84 (5.2\%) if every NTP socket was a client. The ephemeral-port terms came
partly from bulk addition of undefined ports to a review queue that was never
completely emptied. One snapshot cannot tell
such a socket from a service. The current tools therefore keep an unnamed port
in the host's ephemeral range apart from the other undefined ports. The policy
names it for review, a TCP one is marked to be defined only if the port is
fixed, and a UDP one is not offered for definition at all. Bulk addition then
no longer turns a client socket a snapshot happens to catch into a term, and
two runs on an unchanged host give the same terms (P2).
Over a stock-image baseline (Section~\ref{sec:baselines}) the stock NTP and
DHCP client sockets drop out too, and on the exercise inventories 7 of the 84
keep a term. Leaving a port out fails closed. A malicious process named like
a stock one on an ephemeral port, an \texttt{avahi-daemon} on 50000 say, falls
to the default drop, and the baseline diff flags it when its executable differs.

A term is emitted only for a protocol and port that resolve to a named
service in the Aerleon service definitions. Synthesis collects
unrecognized ports into a candidate definitions file. Until an operator promotes that file into the definitions (appending to
\texttt{services.yml}, or keeping it as a separate file under
\texttt{def/}), those ports have no term and remain under the terminal
default-drop, so the default stays fail-closed. Promotion is light work,
because the annotated inventory already records the process and executable behind
each socket. Obvious services are named on sight; the rest are placed in a candidate file
for review by someone who identifies them.

One scan serves both audiences of P3. The candidate file is machine input to
the definitions. A companion report for the human lists every network-facing
listening port in the environment, known and unknown, with the process behind
it and the hosts that expose it. The report is the environment's observed
total attack surface.

Operators, who need not be firewall specialists, sort the report's findings
three ways. A network-reachable service that should bind to loopback only is
a configuration issue, fixed on the host and verified by re-collecting,
since a rule would hide the misconfiguration. A legitimate listener with too
broad a source is a policy decision, made by editing and committing the
YAML. An unexplained listener, or a known port bound to the wrong
executable, is an incident, escalated to incident response, with the policy
tightened only as containment.

Per P5, synthesis never overwrites an existing policy file, and a file is
generated only for hosts not yet under management. For hosts that are, a change in listener state
surfaces as the diff between a regenerated proposal and the authoritative policy (P4);
applying that delta to the authoritative file is currently a manual merge
(Section~\ref{sec:discussion}).

\subsection{Tighten}
\label{sec:tighten}
The tightening tool reads the flows observed against each (host, port) over
a lookback window, from the Arkime~\cite{arkime} API or from a flow file built
from another source such as Zeek~\cite{paxson1999bro} logs of the capture, and
resolves each observed source to its host token. It
replaces \texttt{ANY} with those tokens directly, substituting a broader
group token only where the group's actual members cover several observed
hosts without admitting more unobserved hosts than they cover. A chosen
group that over-permits is flagged, and the exact observed set is emitted
to a companion file so the operator can define a tighter group. The
result must fit within a small budget (default five tokens); beyond that
the tool proposes a new group instead of a long list. If any source is
an unresolvable external address, the term keeps \texttt{ANY} and the
observed sources are recorded as a comment for operator judgment. Three
artifacts make the proposal reviewable (P3). They are the tightened policy, a
\emph{blocked-flow preview} listing observed traffic the tighter policy
would have denied, and \emph{log-drop candidates}, accept terms that
matched no flow in the window. A candidate is proposed as a logged deny, so
what it would refuse is still recorded before anyone removes it (P5). The
version used in the exercise only listed terms with a specific source and no
flow as dead-rule candidates. A listener at \texttt{ANY} that nothing reached
is the same finding, so the released code covers those too and proposes the
logged deny. Egress terms are derived analogously
for hosts whose egress policy is still a placeholder. The proposal
reaches the operator as a diff against the authoritative policy
(Figure~\ref{fig:tighten}), so reviewing a host means checking a handful of
changed source tokens.

\begin{figure}[t]
\centering
\begin{lstlisting}
--- a/policies/pol/web1.yml
+++ b/policies/pol/web1.yml
   - name: allow-tcp-HTTPS
     destination-port: HTTPS
-    source-address: ANY
+    source-address: WORKSTATIONS
   - name: allow-tcp-SSH
     destination-port: SSH
-    source-address: ANY
+    source-address: NET_ADMIN
\end{lstlisting}
\caption{A tightening proposal as a git diff: \texttt{ANY} narrowed to
the tokens observed in traffic. Two changed source lines are the whole
review decision (P4).}
\label{fig:tighten}
\Description{A git diff of two firewall policy terms in which an ANY
source is replaced by the specific address tokens observed in traffic,
two changed source lines constituting the entire review decision for the
host.}
\end{figure}

\subsection{Compile and deploy}
\label{sec:compile}
Per-host policies compile natively to nftables and Windows advfirewall.
For the centralized layer, a zone-merge tool aggregates per-host policies into per-zone
policy (Figure~\ref{fig:example}, lower panel). Terms whose sources all lie
inside the zone are left out, and each such port gets an explicit deny instead of falling to
the terminal rule. The tool lets that rule start as \texttt{log-accept} while a
zone is observed and move to \texttt{log-drop} and \texttt{drop}, a progression
the exercise did not use. The explicit deny keeps these ports closed from
outside at every stage, and the terminal rule logs only traffic no term names. Identical terms across hosts merge into one term, scoped
to the contributing hosts or, where they make up most of a zone group, to
that group. Such a term also admits the group's other members, and
lists them in an \emph{also covers} note.
Same-port terms with differing
sources raise a warning for review. Zone policies also carry a \emph{ghost-host} drop, a
default-deny on the zone subnet ordered after the allow terms, so that zone addresses belonging
to no host policy (unmanaged or rogue machines) are isolated by
default.

Deriving policy host-first has a consequence that the policy-analysis and
rule-inference literature does not surface, because that literature treats
the firewall as a single central artifact to write or verify
(Section~\ref{sec:related}). Every host gets its own narrowly-scoped
policy regardless of which zone it sits in, so a same-zone neighbor is
held to the same source restriction as an external one. The central
firewall cannot enforce this even in principle, because it never sees
intra-zone traffic, which is why the zone merge leaves such terms out.
Limiting lateral movement, a design goal of the per-host policies, falls to
the host layer alone, and Section~\ref{sec:drilldowns} measures how well it
held.

Deploying a merged ruleset needs an Aerleon generator for the target
platform. OPNsense has none, and the nftables generator targets a single
host, not a multi-interface centralized firewall. A converter for the small
subset of the language \firru{} uses is cheap to write, and without one the
ruleset serves as documentation for configuring the device
(Section~\ref{sec:adoption}).

Taken together, the per-zone policies compose a \emph{virtual central
firewall} spanning every zone. No such device exists in the network, and
nothing deploys from it. It is the union of the per-zone outputs. As one
document it is the environment's total declared attack surface, reviewable
and diffable, and also the authoritative record of every permitted
cross-zone relationship. Security reviews ask for this record and rarely
get it. Here it is a deterministic projection of the per-host policies,
where usually it would be a hand-maintained diagram. The attack-surface
measurements of Section~\ref{sec:eval} are computed over this aggregate,
reconstructed at each commit.

\subsection{Validate}
\label{sec:validate}
Validation sets the policy against observed traffic in two ways. Detectors
compiled from the policy catch violations as they happen, and are described
here. Comprehensive matching of traffic against the policy classifies every
flow, and is the basis of the evaluation (Section~\ref{sec:eval}). Both read
the policy text and need no device state.

Detecting the \emph{absence} of a blocked packet beyond the firewall would
need two synchronized taps and would be ambiguous with packet loss. The
detectors look instead for the \emph{consequence} of a failed block. A SYN-ACK
from a protected host on a restricted port to a disallowed source shows that
the host answered~\cite{rfc9293}. Where policy forbids the answer, the answer
is the violation.

A compiler emits BPF filter expressions for each term of a host policy. A
SYN-ACK to a disallowed source means that both layers failed, the centralized
firewall passing the connection and the host firewall admitting it. A SYN
from the same source to the same service, seen past the centralized
firewall, implicates only the centralized layer. With suitable tap placement, a detection therefore names
the layer that failed.

Aerleon and Capirca already emit packet filters from policy through their
\texttt{pcap} target~\cite{aerleon, capirca}, and \firru{}'s inbound-SYN
detector is essentially that target with two small fixes, which a pending
upstream change also makes.
The new part is the detector for the consequence of an \texttt{ACCEPT} term,
the answering SYN-ACK.

Catch-all filters cover the ports no term allows. Seen behind the centralized firewall,
a SYN on such a port is the earliest sign that the firewall is down, and it
needs no listening host. The filters run live under tcpdump, on a firewall's own
interfaces where the side is known, or retrospectively as Arkime queries. The compiler also emits nmap test cases that check, from a
chosen source, that the policy's closed ports are closed and its open ports
open. In the exercise the only host I could run them from was a management host.
The policy admits such a host to the management ports by design, so the test
cases could not show whether those ports were closed to everyone else. An
unprivileged host in each zone could run the same checks with bash alone
(Section~\ref{sec:discussion}).

Figure~\ref{fig:bpf} shows the filters for the \texttt{db1} \texttt{POSTGRES}
term of Figure~\ref{fig:example}, the minimal single-source case. A tightened
term with five source tokens over both address families compiles to a stack
of negated \texttt{src net} clauses that nobody would write or audit by hand.
Generating the filters per address family also exposes family drift. If a
term's sources resolve to one family only, the other family's arm has no
exclusions, and any hit on it is a violation. The IPv6 drift of
Section~\ref{sec:drilldowns} would fire such a detector.

\begin{figure}[t]
\centering
\begin{lstlisting}
# db1 POSTGRES (tcp/5432) restricted to web1
#   web1 = 192.0.2.10 / 2001:db8::10   db1 = 192.0.2.20 / 2001:db8::20
# SYN inbound: centralized FW failed, host FW may hold
((dst host 192.0.2.20 and tcp dst port 5432
    and tcp[13] & 0x12 == 0x02 and not (src net 192.0.2.10/32))
 or (dst host 2001:db8::20 and tcp dst port 5432
    and ip6[6] == 6 and ip6[53] & 0x12 == 0x02
    and not (src net 2001:db8::10/128)))
# SYN-ACK outbound: both firewalls failed
((src host 192.0.2.20 and tcp src port 5432
    and tcp[13] & 0x12 == 0x12 and not (dst net 192.0.2.10/32))
 or (src host 2001:db8::20 and tcp src port 5432
    and ip6[6] == 6 and ip6[53] & 0x12 == 0x12
    and not (dst net 2001:db8::10/128)))
\end{lstlisting}
\caption{Violation-detection filters generated from one tightened term, one
arm per address family. The IPv6 arm reads the TCP flags at
\texttt{ip6[53]}, so a packet with an extension header escapes it.}
\label{fig:bpf}
\Description{A listing of generated packet-filter expressions that detect
violations of one tightened term, distinguishing an inbound SYN from a
disallowed source (centralized firewall bypassed) from an answering
SYN-ACK (both firewall layers failed), with the layer attribution
encoded in the filter.}
\end{figure}

The detectors are targeted, each firing only on a violation signature and
carrying its layer attribution, and cheap enough to run live or as a
standing Arkime query. Their offline counterpart, comprehensive conformance
matching, classifies every observed flow against the full policy, and the
evaluation replays every historical policy state with it
(Section~\ref{sec:eval}). Because both read the policy text and not device
state, they work before and after deployment. A candidate policy can be
dry-run against recorded traffic, showing what it would block; for all 296
policies, a 30-minute window takes about 15 seconds.
A ruleset that never loaded, sits on the wrong interface, or was
reverted shows as violation filters firing across many terms at once, so
whether the firewall runs the generated rules is answered from traffic
alone.

\subsection{Correctness of the artifacts}
\label{sec:correctness}
Validation checks the network against the policy. Whether the policy and the
artifacts derived from it are correct with respect to their inputs is a
separate question. A policy denotes, for each host and address family, the
set of (source, protocol, port) tuples it admits under first-match
evaluation, with tokens resolved to address sets and \texttt{ANY} the
universe. The pipeline is built to hold four properties over that
model, and its tests check each.
\begin{enumerate}
\item \emph{Coverage.} Synthesis gives a term to every listener on a
collected host whose port a service definition names, wherever the port
lies. Loopback-only binds, which no term could match, are dropped at
collection. A listener on a port no definition names is listed for review:
an operator adds a definition for a real service, which gives it a term, and
leaves a client socket out. A host never collected has no policy. From outside the zone it still gets
the services a merged term admits to its whole zone group, which the
\emph{also covers} note lists, and the ghost-host drop denies the rest
(Section~\ref{sec:compile}). Within the zone nothing protects it.
\item \emph{Change classification.} Tightening only proposes. Its sources are
whatever traffic showed, so it does not by itself guarantee narrowing.
The diff classifies every change by set inclusion of the resolved sources
as narrowed, widened, or unchanged, and flags widening for review.
\item \emph{Address families.} Where the collector can tell, as \texttt{ss}
can, a dual-stack listener serves both families and one with
\texttt{IPV6\_V6ONLY} set serves IPv6 alone. Where it cannot, on Windows and
from \texttt{netstat}, a lone IPv6 wildcard is read as dual-stack, erring
toward keeping the IPv4 term. A term whose sources resolve to one family
admits nothing in the other, where its detector flags any packet, and a diff
reports a dropped family.
\item \emph{Zone merge.} For traffic from outside the zone, the zone policy
admits whatever a host policy admits. It admits more only where the merge
scoped a term to a whole zone group, and then only to the group's other
members, which the term's \emph{also covers} note lists
(Section~\ref{sec:compile}).
\end{enumerate}
Example-based tests in the released code cover each property. The zone merge,
whose failure would be silent, is also tested over generated IPv4 and
dual-stack fleets and
checked exhaustively on a public dataset~\cite{lspr24}, with
Batfish~\cite{fogel2015batfish} as an independent check for IPv4 and an
exact checker of my own for both families. All 225 zone--host pairs there
are equivalent, and on 200 policies mutated by a single change the two
checkers agree on every IPv4 verdict. A proof that a
correct policy is enforced is out of scope, because enforcement depends on
the network. That is what the validation layer measures.

\section{Validation: Locked Shields 2026}
\label{sec:eval}

\begin{figure*}[t]
\centering
\includegraphics[width=\linewidth]{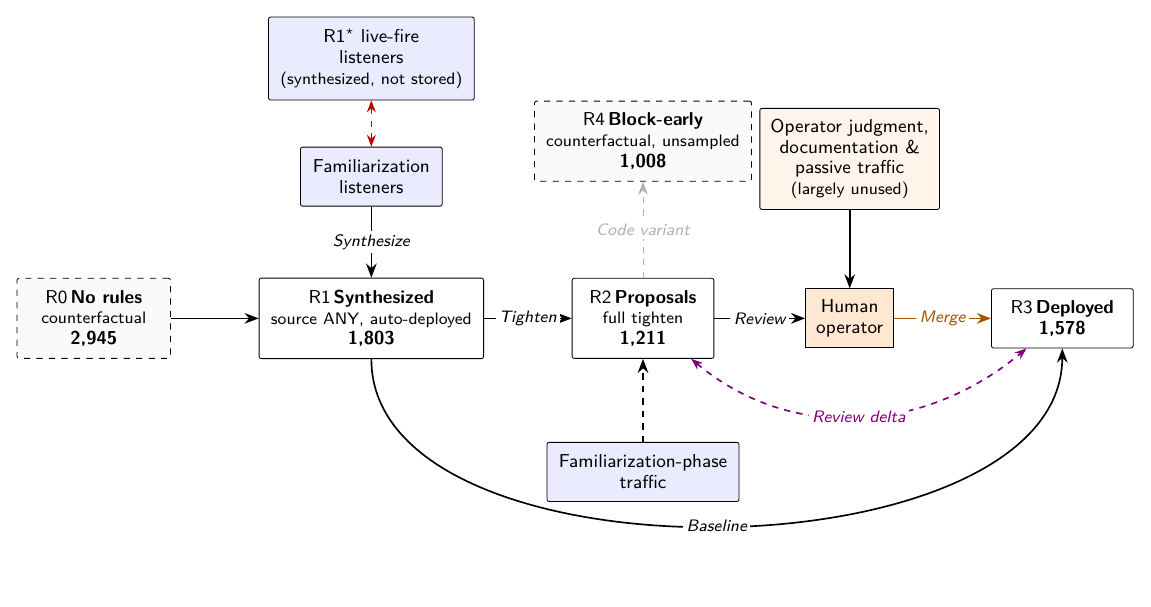}
\caption{Policy variants R0--R4 and the reached-service attack surface
each admits. \emph{Solid} arrows are the deployed path, \emph{gray dashed}
the counterfactual block-early variant. The
\textcolor{red!75!black}{red} edge compares R1 with the live-fire listener
inventory R1$^\star$ (Section~\ref{sec:newlisteners}), and the
\textcolor{violet}{purple} edge the deployed policy with the full proposal
set.}
\label{fig:variants}
\Description{A left-to-right provenance graph of five policy variants. R0 (no
rules, surface 2,945) leads to R1 (synthesized, 1,803), tightened into R2
(proposals, 1,211), a subset of which human review merges into R3 (deployed,
1,578); a counterfactual block-early variant R4 (1,008) branches off R2. Familiarization
and live-fire listener boxes sit above R1, and each policy node is labeled with
the red-team attack surface it admits.}
\end{figure*}

The tool was developed for the Locked Shields 2026
exercise~\cite{ccdcoe2026ls26} and deployed by one of the sixteen
defending blue teams. The primary goal was to
generate effective Linux host firewall rules as part of the whole team's
defensive process. Windows and centralized firewall rules were secondary
goals and were only partially achieved. Figure~\ref{fig:variants} maps the policy
variants and how each was derived and scored. The solid arrows trace the
deployed path. Familiarization listeners are synthesized into a per-host
policy (R1), auto-deployed with only management ports closed
(Section~\ref{sec:synthesize}). Observed familiarization traffic tightens it
into the proposal set (R2, Section~\ref{sec:tighten}). A human operator merges a subset of those
proposals onto the R1 policy to produce the deployed policy (R3,
Section~\ref{sec:adoption}). R0 and R4 are counterfactuals. R0 has no
pipeline at all. R4 is block-early, dropping each sample-free service to
loopback, a design choice set aside for conservatism
(Section~\ref{sec:ladder}). Each node's number is the reached-service attack
surface it admits: red-team source--service pairs that reached a service
that ever answered and that the policy would permit, with one policy applied
to the whole capture. Table~\ref{tab:phase2x2} instead counts against the
policy in force at each moment, so its marginals are not differences between
node numbers. The reductions are uneven. Synthesis and automatic
deployment remove the most (2{,}945 to 1{,}803), and the human review pass a
smaller share (1{,}803 to 1{,}578). R3 (deployed) sits above R2 because only a subset of
the proposals was merged, so the full auto-merged proposal set would have been
tighter than what was deployed. The subsections below treat the variants
and both set-difference analyses.

The exercise network consisted of three major segments (industrial
control, public critical infrastructure, and military systems), each
behind its own centralized firewall from a different vendor, with a 5G
telecommunications core inside one of them, plus cloud-based services and
small special-purpose networks. A fourth firewall technology, which no
preparation had anticipated, appeared partway through the exercise, used for
two new subsegments. In the final phase, 210
devices were under blue team control. Of these, 160 carried policies in the
repository at the final commit, and three more were managed by hand outside
it (the repository caveat below). The enforcement results below count every host the committed policy
covered. Two segments, the 5G core and Kubernetes, never deployed generated
rules, and there and on the centralized firewalls the policy served only as a
reference (Section~\ref{sec:adoption}). Their pairs count as scope
rather than failure (Table~\ref{tab:attribution}), and
Section~\ref{sec:drilldowns} gives the rate without them. The firewall work was a small,
part-time effort within a much larger defending team. It spanned a two-week
exercise window (Table~\ref{tab:timeline}); new hosts arrived even during live
fire.

\begin{table}[tp]
\caption{Timeline of the deployment, dates in UTC.}
\label{tab:timeline}
\small
\begin{tabular}{@{}>{\raggedright\arraybackslash}p{0.13\linewidth}>{\raggedright\arraybackslash}p{0.62\linewidth}>{\raggedright\arraybackslash}p{0.17\linewidth}@{}}
\toprule
Date & What happened & Section \\
\midrule
14--15 April & Socket inventories, with a 30--60 minute flow snapshot per host; synthesis & \ref{sec:datasources} \\
16 April & Tightening proposals, 232 terms, mostly in one run & \ref{sec:proposals} \\
20 April & Adoption begins: 24 narrowed terms committed & \ref{sec:proposals} \\
21 April & Full access, all implants in place. Full capture, 03:00--15:00; listener inventories; 23 more terms adopted that day and night & \ref{sec:datasources}, \ref{sec:newlisteners} \\
22--23 April & Live fire. Inventories and Windows build change, 22 April; 5 adopted & \ref{sec:attacks}, \ref{sec:adoption} \\
\bottomrule
\end{tabular}
\end{table}

The first familiarization morning shows the working tempo. A fleet-wide Linux
collection timestamped 09:51 became a 196-file reviewable policy set (about a
hundred hosts and their namespaces) committed at 09:56:57. Under an hour of
loader and service-definition adaptation took the fleet from first contact to
a reviewable policy, and compiled nftables for the centralized gateway
followed before noon. The repository dates review-readiness, not enforcement.
Still, the first morning already shows the proportion that held for the whole
exercise, with generation taking minutes and review setting the pace.
For tightening, flow retrieval was the bottleneck. The monitoring
infrastructure provided to the team was an Arkime instance whose API, in the
configuration supplied, intermittently refused bulk queries (HTTP~403). The
plan had been to tighten all hosts from 30--60 minutes of flow data and then
iterate on individual hosts from subsequent traffic. A quick remedy, retrying and fetching flows one
host at a time, provided the flow data tightening needed, but the approach was
fragile. After the exercise,
I reproduced the issue in a lab and concluded that querying Elasticsearch
directly would have been the better approach, although the queries would
then depend on the exact version deployed. The final design, used for the
analysis, feeds the packets to Zeek and stores its records as Parquet, which
keeps up with real time (Section~\ref{sec:attacks}). A full
collection-to-tightening cycle over the fleet was never timed. With the
current tools, synthesis over 296 inventories, namespaces included, takes 16 seconds, proposals
from a twelve-hour capture about four minutes, and compiling 160 host
policies one second, so flow retrieval and review set the pace.

The tool was new and first tested during the exercise, so the design was
conservative, to minimize the risk of service disruption. Any listener
observed during familiarization defaulted to an \texttt{ANY} source, except
management traffic, which was well defined in advance and restricted from
the start. A service with no observed flows was treated as missing data and
not as evidence of disuse, so no tightening was proposed for it, and
tightened terms went to human review instead of being applied automatically.
The block-early counterfactual (Section~\ref{sec:ladder}) weighs that caution
against its cost.
The data sources were limited to those requiring no additional host
instrumentation and no ongoing operator effort.
\subsection{Data sources}
\label{sec:datasources}

The evaluation rests on four records, each independent of the others.
The first is the \emph{policy repository history}. Every pipeline artifact
is version-controlled (P4), so the git log is a timestamped, attributed record
of every policy state the environment passed through, and the evaluation
needs no instrumentation beyond the pipeline's normal operation. The second
is \emph{full packet capture} of the exercise network, collected by
infrastructure provided during the exercise and made available after it,
merged across collection points and filtered to the team's addresses. The
copy available does not identify the point that collected each packet. Address translation applied to outbound
traffic, which the capture shows on both sides and the enforcement matrix
does not score.
Coverage is complete from the full-access day onward and partial for the
first familiarization week, so the early-phase rows of the analysis inherit
the thinner record.
The narrowing adopted on 20 April rests on the per-host flow snapshot alone,
since full capture begins on the 21st (Table~\ref{tab:timeline}).
The third is the \emph{red team address list}, released after the
exercise. It is a deliberate superset of every address the red team could
have used, hijacked address space included, so its labels are certain in
one direction. A flow from an external address outside the list is not
red-team activity. A flow from inside it is treated as an attack attempt,
an over-approximation that includes addresses the red team never used and
address space shared with legitimate services. Red-team counts below are
accordingly upper bounds for traffic from outside, while relayed internal
traffic carries no label and is undercounted (Table~\ref{tab:assumptions}), and the clean-traffic classifications that the
cost analyses rest on are conservative.
The fourth, structural input is the \emph{availability scoring configuration}, the
set of (host, port, source) tuples that the exercise scoring system requires
to remain reachable. No tightening can drive the attack surface below
these tuples.

The repository record is faithful but incomplete. Three policies, for
workstations in a segment added late, were generated under time pressure and
copied to the hosts by hand without being committed, bypassing the
workflow's highest-friction step, deployment. The hosts came online in the
final hours and drew no red-team ingress, so folding their recovered
policies back in changes no figure reported here.

\paragraph{What the evaluation assumes about its observations}
Every result below rests on observations taken inside a hostile network, and
each source can be wrong in a known way. Table~\ref{tab:assumptions} lists
what the evaluation assumes of each, what would break the assumption, and
which way the results move if it breaks. Only one failure is known to
flatter the enforcement rate: a lost SYN-ACK, which reads as a block. The
others lower the rate, leave it unchanged, or move it in no fixed direction.

\begin{table}[tp]
\caption{Assumptions about the observations, what would violate each, and the
effect on the results. Rate is the enforcement rate of
Section~\ref{sec:attacks}.}
\label{tab:assumptions}
\small
\begin{tabular}{@{}>{\raggedright\arraybackslash}p{0.21\linewidth}>{\raggedright\arraybackslash}p{0.25\linewidth}>{\raggedright\arraybackslash}p{0.49\linewidth}@{}}
\toprule
Assumption & Violated by & Effect \\
\midrule
Host state at collection is honest &
A compromised host planting or hiding a listener &
A planted listener becomes a policy term (Section~\ref{sec:discussion}). A
listener a rootkit hides gets no term, so it is denied and outside the
rate. \\
The socket inventory is current &
Services starting or stopping after collection &
The conditioning errs both ways (Limitations, item~1).
Section~\ref{sec:newlisteners} treats later listeners. \\
An answering SYN-ACK means the host answered &
--- &
It shows that the host answered, not that the handshake completed or the
service was used~\cite{rfc9293}. ``Admitted'' means answered. \\
The capture holds every packet on its path &
Capture loss, asymmetric routing, or traffic on unmonitored paths &
A lost SYN-ACK reads as a block and \emph{raises} the rate. Records with
return traffic but no SYN-ACK mark 8 of the 736 blocked pairs. Read as
admitted, they lower the rate from 67.6\% to 66.9\%. A lost SYN
removes the attempt. Unseen traffic yields no tightening evidence
(Limitations, item~4). Coverage is partial in the first week. \\
The tap sees the layer it is credited with &
Placement that puts both firewalls on the tapped path &
Layer attribution is a candidate only, as tap positions are not
recoverable. The rate cannot separate host from
centralized blocks. The intra-zone slice isolates the host. \\
The committed policy is the policy in force &
Deployment lag, drift, or uncommitted changes &
Counted as \emph{enforcement failed}, which lowers the rate, and attributed
in Section~\ref{sec:drilldowns}. Lag from commit to deploy explains almost
none of it. Even with two hours allowed, at most 9 of the 353 failed pairs were
admitted only soon after their host's policy changed. Dropping them gives
68.2\%. \\
Capture and repository clocks agree &
Clock skew &
The capture host is NTP-synchronized, and commit times come from operators'
machines. No failed pair was admitted only within 30 minutes of a change to
its host's policy, so minutes of skew turn no failure into lag. Skew can move
a pair into a neighboring phase. \\
A flow is what Zeek reconstructs &
Another reconstruction: Arkime sessions, a firewall's connection tracking &
Each splits and joins connections differently (timeouts, mid-stream pickup,
tunnels). Live tightening read Arkime's sessions and the evaluation Zeek's.
A pair is admitted if any of its flows drew a SYN-ACK, so splitting or
joining flows moves no pair, but a connection one tool records and another
misses does. Unmeasured except in the detector test
(Section~\ref{sec:attacks}): packets and Zeek disagreed on 7 pairs. \\
The address list marks the red team &
Shared or hijacked address space; traffic relayed through a foothold &
The list is a superset, so red-team counts are upper bounds and clean counts
conservative. Relayed traffic carries internal addresses and no label, so
movement inside the network is undercounted
(Section~\ref{sec:newlisteners}). \\
\bottomrule
\end{tabular}
\end{table}

\subsection{Attack surface over time}
\begin{figure}[t]
\centering
\includegraphics[width=\linewidth]{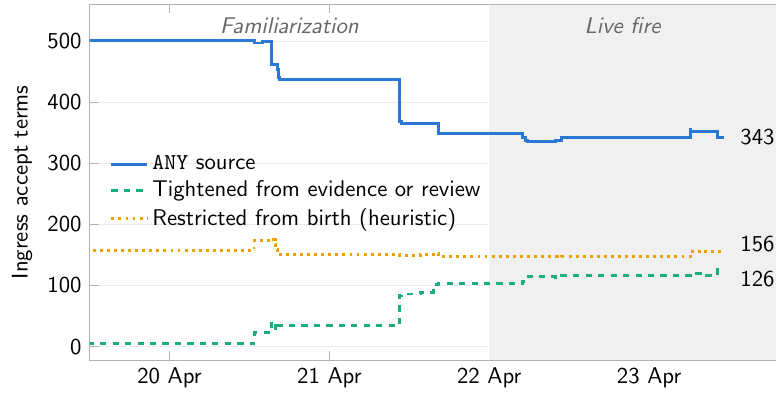}
\caption{Declared ingress attack surface per policy commit, Linux hosts,
times in UTC. Open (\texttt{ANY}-source) accept terms fall as tightened terms
rise, while the heuristic band stays nearly flat. Live-fire days are
shaded.}
\label{fig:surface}
\Description{A line chart of ingress accept terms from 19 to 23 April. The
ANY-source curve falls from about 500 to 343, almost all of the fall on 20
and 21 April, the familiarization window. The traffic-tightened curve rises
from about five to just over a hundred across those same two days, then
flattens across the shaded live-fire days of 22 and 23 April, ending at 126.
The born-restricted heuristic band stays between about 150 and 175, ending at 156.}
\end{figure}

For each commit on the main line of the policy repository, the policy tree
is checked out and the \emph{declared attack surface} computed over the all-zones virtual
merge of Section~\ref{sec:pipeline}. The surface is the set of (host,
protocol, port, source scope) tuples accepted by the policy in force at that
time. The walk covers the Linux hosts. The Windows policies (1{,}108 accept
terms at the end of the exercise) took a different path
(Section~\ref{sec:adoption}) and carry source restrictions from their own
service definitions, so they do not split into the classes below. Source
restrictions are counted in three classes. \texttt{ANY} is
unrestricted. Heuristic restrictions are applied at synthesis from
environment knowledge, to management and link-local services restricted from
birth. Tightened restrictions are narrowed by traffic evidence or operator
review. The classes make the curve readable, because heuristic restrictions
appear instantly at onboarding while the tightened class measures the loop
in operation. The repository walk shows the heuristic band
between 147 and 175 terms from onboarding onward, and the tightened class rising to 126
at exercise end (Figure~\ref{fig:surface}). The rise is front-loaded into
familiarization. Fewer than ten terms were tightened before the first
environment-wide run, 115 when live fire began, and 126 by the end. Only
eleven terms were narrowed during the two days under active attack. The class
counts every narrowed term, the operators' own edits included, so it exceeds
the 52 adopted proposals of Table~\ref{tab:termfunnel}. Tightening was thus mainly a
familiarization-time activity, done while learning traffic was available
and before the adversary arrived, and it slowed under attack.

One feature of the curve needs explanation. The host inventory kept moving
during the live phase, for two reasons. Some systems had been
missed by the initial reconnaissance and surfaced only under way, and the
exercise introduced new hosts in two batches. Both classes went through the
standard path of observation, synthesis, and review, compressed to hours.
The zone policies in the repository are excluded from this measurement. In
this exercise they were regenerated opportunistically as documentation, so
their commit history records when the operator had time to refresh them, not
the enforcement state of the centralized firewalls
(Section~\ref{sec:adoption}).
Plotted against the exercise timeline, the measurement shows the central
operational claim as a curve. The attack surface contracts from the initial
fully-permissive synthesis (R1 in Figure~\ref{fig:variants}) toward the
scored-service floor, through policy states that an operator reviewed and
committed one by one.

\subsection{Proposals and adoption}
\label{sec:proposals}
The repository holds the proposal tree (\texttt{policies/tighten/}, the R2
proposals) and the authoritative tree (\texttt{policies/pol/}, the deployed
policy R3) side by side, so the human review left a record. One operator ran
tightening for the whole environment, and the operators responsible for each
system decided adoption, so the two trees separate the pipeline's judgment
from the humans'. The diff between a host's proposal and its authoritative
policy is that host's review queue. The proposal tree also served as an
informal inbox (``not sure about this, someone look at it''), and not every
operator used it systematically, so the pending count in Table~\ref{tab:termfunnel} describes a shared
workspace rather than a strict queue. Generating proposals took one operator
and one command once the flows were retrieved. Flow retrieval
(Section~\ref{sec:eval}) and review capacity were the limits, and
tightening was used less than it could have been.
At the final commit 160 hosts carried policies. The remaining hosts had no
committed policy, among them the hand-managed hosts of the repository caveat. The 5G core and the Kubernetes segments were
analyzed by the pipeline but opted out of enforcement
(Section~\ref{sec:adoption}).

Table~\ref{tab:termfunnel} counts the narrowing term by term. At exercise
end more than three in four proposed tightenings were still pending, and the
adopted ones came late, in waves once the team had assembled, so the latency
measures the backlog clearing under load, not a per-proposal review time.
What was adopted was in force before it was tested. No adopted narrowing came
in reaction to an attack already under way, partly because active attacks
began after the familiarization tightening was largely complete. The
narrowing was ready early, and the delay came from review capacity, the step
where supervised automation would help most (Section~\ref{sec:discussion}).

\begin{table}[tp]
\caption{Source narrowing of individual ingress terms, from the policy
repository and, for the adopted terms, the capture. Latency is from the
proposal's first appearance to the commit that adopted it.}
\label{tab:termfunnel}
\small
\begin{tabular}{@{}>{\raggedright\arraybackslash}p{0.42\linewidth}r>{\raggedright\arraybackslash}p{0.42\linewidth}@{}}
\toprule
Terms & Count & Detail \\
\midrule
Proposed for source narrowing & 232 & mostly in one run, 16 April \\
\quad adopted into the authoritative tree & 52 & by date in Table~\ref{tab:timeline}; median four days, eight same-day \\
\quad pending at exercise end & 180 & \\
\midrule
Adopted, matched to a service in the capture & 49 & \\
\quad tightened before first red-team contact & 26 & median 1.8 days ahead \\
\quad never reached by the red team & 23 & \\
\quad tightened after an attack began & 0 & \\
\bottomrule
\end{tabular}
\end{table}

Most services under policy never had evidence to tighten with. Of the 2,048
distinct (host, port) services carrying an ingress accept term at the final
commit (691 on Linux hosts from the 625 terms of Figure~\ref{fig:surface}, and
1,357 on Windows hosts, where one term often names a service group of several
ports; fixed ports only), 1,415 drew no observed flow in the twelve hours of full capture on the
familiarization day, more than the tightener had available live
(Section~\ref{sec:datasources}). A traffic-derived method would not have
known these services existed. With no flow there is no rule and no record
that a decision was owed. The socket inventory makes each one a policy
subject with source ANY, putting it before a reviewer.

Commit metadata confirms the account. After merging duplicate author
identities, one operator authored 79 of 83 commits (95\%) from the first
commit in mid-March until the weekend the team assembled. From then on eleven
operators made 128 commits, the preparing operator's share falling to 28\%,
as host operators adopted proposals for the systems they owned. The workflow
did not change, and every decision can be attributed to a person and a time
(P4).

Review attention went to ingress. At the final commit only 9 of 160 hosts
carried real egress restrictions (74 terms), and the other 151 kept the
placeholder allow-any term, although the tooling had drafted restricting
terms from each host's few observed destinations. Egress lacked an owner with
attention to spare. An account of policy automation that assumes egress will
be tightened ``when there is time'' should expect that time not to arrive.

\subsection{Attacks against the surface}
\label{sec:attacks}
The results below rest on the conformance matching of
Section~\ref{sec:validate}, applied \emph{post hoc}. Each flow is replayed
against the policy in force, since the compiled detectors saw little live use.
The detectors were tested on a 46-minute slice of a one-hour
capture from the last live-fire morning, while the committed policy was
constant (3.3 million flows). The detector for a failed host firewall, a
SYN-ACK to a source the policy denies, fired on 236 of the 250 pairs that
matching found denied and admitted. Of its 145 other alarms, 138 fall on hosts
not enforcing the committed policy: the centralized firewalls and Kubernetes
nodes, which used it as a reference, and the domain controllers, none of which
blocked every denied attempt in any hour. The other 7 are pairs for which Zeek
recorded no connection or no SYN-ACK. Of the 14 misses, 6 were on the
Kubernetes nodes, where no detector would run, and 8 traveled inside a tunnel
that a filter on the outer headers cannot see. The test exposed compiler
defects, now fixed. Because the capture merges collection points, it tests
that a detector fires, not the layer it names.

Each red-team flow is classified on two axes. The \emph{policy verdict},
\emph{allow} or \emph{deny}, comes from matching the five-tuple against the
policy in force at the flow's timestamp, reconstructed from the repository
history. The \emph{practice outcome} comes from the capture, from which
Zeek~\cite{paxson1999bro} reconstructs the flows. A TCP attempt is admitted
when Zeek records a SYN-ACK from the responder and blocked otherwise, so an RST
refusal and a silent drop are both blocks. UDP lacks this distinction, and
return traffic cannot tell a drop from a silent service, so the rate leaves
UDP out. The two axes give four cells.
\begin{itemize}
\item \textbf{deny / blocked.} Enforcement worked.
\item \textbf{deny / admitted.} Enforcement failed, in the pipeline or its
deployment. Isolated instances point to a bypassed rule, and instances
clustered across many terms in one window to a ruleset not in force, such as
a failed deployment or a reverted device.
\item \textbf{allow / admitted.} The attack used surface the policy left
open, scored services included. This residual risk is a policy decision that
no firewall pipeline removes.
\item \textbf{allow / blocked.} Deployed state looks tighter than the reviewed
policy, with the caveat given below.
\end{itemize}
Red-team counts are upper bounds (Section~\ref{sec:datasources}), so the
direction of the label bias is known.

\paragraph{What a blocked attempt does and does not prove.}
A block is a SYN with no answering SYN-ACK, and a denied attempt against a
closed port looks the same whether a firewall dropped it or nothing was
listening. Under continuous port sweeping that ambiguity dominates. Of 82,056
denied pairs blocked every time, 81,318 hit ports where the collection record
shows no listener for their address family, and two more, left out below, hit hosts never collected.
All 658 RST-answered pairs, which signal a reachable host with a closed
port, fall in this group.

The pipeline resolves this with what it already collects. Conditioning the
matrix on each host's stored listener snapshot (Section~\ref{sec:pipeline};
all but 14 taken on 14 April) sets aside 81,392 denied pairs on ports with no
recorded service, the 81,318 above and 74 answered at least once by services
the snapshot missed. These are \emph{not measurable from flows} and are kept
as a count. The default drop that closes such ports does real work against
listeners that appear later (Section~\ref{sec:newlisteners}), but it cannot be
scored as enforcement. The scored attempts are counted as distinct (source
address, host, port) TCP tuples, the \emph{attacker--service pairs} of the rest
of the paper. A host's IPv4 and IPv6 addresses resolve to the one host of the
policy, while each source address, of either family, is a source of its own. Each pair is classified once: \emph{admitted} if any attempt drew a
SYN-ACK, \emph{blocked} only if every attempt was blocked. Of the 1{,}089
denied pairs on a live service, 736 were blocked every time
(\emph{enforcement demonstrated}) and 353 were admitted at least once
(\emph{enforcement failed}). The ratio is the \emph{enforcement rate}
reported throughout:
\[
  \text{enforcement rate}
  = \frac{\lvert\text{denied pairs, never admitted}\rvert}
         {\lvert\text{denied pairs}\rvert}
  = \frac{736}{1{,}089} = \textbf{67.6\%}.
\]
Enforcement was not fixed, and 133 of the 353 failed pairs were also blocked
at other times. Of these, 48 were blocked only on records that show return
traffic without the SYN-ACK, which is capture loss
(Table~\ref{tab:assumptions}), and 26 were admitted only in a warm-up window,
when host firewalls were off by design. Of the remaining 59, 20 were admitted
before being blocked, 8 were blocked before being admitted, and 31 alternated.

The rate answers one question: where the policy said no to a live service,
did the network hold every time? It does not measure how much of the attack
was stopped, since most of the attack came through services the policy
allowed. The policy allowed 1{,}116 admitted pairs, and 783 of them survive
every policy variant, all but eight on scored services kept reachable by
design (Section~\ref{sec:ladder}). The rate also includes blocks by the
centralized firewall, which the exercise did not instrument. Only the
intra-zone slice (Section~\ref{sec:drilldowns}) isolates the host firewall.

Table~\ref{tab:denyorigin} splits the denied pairs by the part of the
committed policy that denied them.
Of the 1{,}089, 777 (71\%) fall on management ports, which the heuristic
restricts from birth, and enforcement was weakest there. Tightening denied 44
pairs as proposed, all of them blocked, and is involved in 184 more through
proposals that operators edited before committing them. That count is an upper
bound, since an edited term may share only some of its sources with the
proposal. Most denials thus came from the least novel part of the design.
Synthesis and tightening add coverage of the remaining services, not
necessarily authenticated or encrypted. There the
policy denied 228 pairs through tightened terms, 174 of them blocked, and 38
through the default drop, 35 blocked.

\begin{table}[tp]
\caption{Denied red-team pairs by the part of the committed policy that
denied them. A restriction's origin is traced through the repository
history to the commit that introduced it.}
\label{tab:denyorigin}
\small
\begin{tabular}{lrrr}
\toprule
Denied by & Pairs & Blocked & Rate \\
\midrule
Management heuristic (SSH, RDP, WinRM) & 777 & 487 & 63\% \\
Tightening, committed as proposed & 44 & 44 & 100\% \\
Tightening, edited by an operator & 184 & 130 & 71\% \\
Source restriction written by hand & 19 & 18 & 95\% \\
No accept term for the port & 38 & 35 & 92\% \\
Explicit deny term & 27 & 22 & 81\% \\
\midrule
All denied pairs & 1{,}089 & 736 & 68\% \\
\bottomrule
\end{tabular}
\end{table}

\paragraph{Enforcement, per phase.}
Table~\ref{tab:phase2x2} gives the conditioned matrix per phase in pairs, so
that retries and repeated scans cannot inflate a cell. Counted by flow, the rate is 58.5\%
(5{,}493 of 9{,}397), but ten pairs carry 28\% of the flows, and an admitted
pair carries more than twice the flows of a blocked one (13.9 against 6.1).
The attacker kept using what got through, and a flow count measures that use,
not enforcement.

The rate varies across the staffed live phases from 63\% to 78\%. The
overnight window, unstaffed and facing only red-team automation, held at 98\%
(126 pairs blocked, two admitted). Automation sweeps ports and lands mostly on
services that are not there, which the conditioning removes. A human operator
finds the service that is running and, on these hosts, the rule that was not,
so the phases that look worst are the ones in which the policy was tested.

The exercise-wide column counts each pair once, so admissions in the warm-up
windows, when host firewalls were not yet enforcing, sit inside the headline.
Of the 353 admitted pairs, 58 were admitted only in warm-up. Dropping warm-up
attempts moves the rate to 71.7\% (749 of 1{,}044). Of the 58, 37 drop out and
21, all among the 26 above, were blocked every time outside warm-up, and eight
blocked pairs tried only in warm-up drop out too. The reported figure is the
conservative one.

\begin{table}[tp]
\caption{Red-team ingress per exercise phase, as (source, host, port) pairs
on recorded listeners (Section~\ref{sec:attacks}). A pair active in several
phases counts in each. Rate: deny blk.\ over denied pairs, where ten or more.
Live phases are half-days ending 10:00Z and 14:00Z. \emph{Changed}: the
mixed pairs of Section~\ref{sec:attacks} admitted throughout before being blocked
(a$\to$b) or the reverse. Pairs that alternate, and blocks seen only as
capture loss, are in neither, and changes that span phases count only in the
total.}
\label{tab:phase2x2}
\begin{tabular}{lrrrrrrr}
\toprule
& \multicolumn{2}{c}{allow} & \multicolumn{2}{c}{deny} & & \multicolumn{2}{c}{changed} \\
\cmidrule(lr){2-3}\cmidrule(lr){4-5}\cmidrule(l){7-8}
Phase & adm. & blk. & adm. & blk. & rate & a$\to$b & b$\to$a \\
\midrule
Outside the phase windows & 169 & 30  & 0   & 1   & --- & 0 & 0 \\
Warm-up, day 0           & 34  & 1   & 0   & 0   & --- & --- & --- \\
Day 0 (familiarization)  & 497 & 134 & 1   & 0   & --- & 0 & 0 \\
Offline gap              & 68  & 309 & 2   & 0   & --- & 0 & 0 \\
Warm-up, day 1           & 67  & 126 & 74  & 17  & 19\% & --- & --- \\
Day 1, AM                & 289 & 218 & 60  & 215 & 78\% & 2 & 1 \\
Day 1, PM                & 422 & 119 & 127 & 302 & 70\% & 1 & 0 \\
Overnight (automated)    & 12  & 614 & 2   & 126 & 98\% & 0 & 0 \\
Day 2, AM                & 310 & 122 & 92  & 156 & 63\% & 13 & 0 \\
Day 2, PM                & 297 & 130 & 42  & 151 & 78\% & 1 & 3 \\
\midrule
Exercise total (distinct) & 1,116 & 402 & 353 & 736 & 67.6\% & 20 & 8 \\
\bottomrule
\end{tabular}
\end{table}

\paragraph{The same limit bounds the fourth cell.}
The listener condition does not remove the ambiguity from
\emph{allow\,/\,blocked} (402 pairs). A service listening at collection may
have stopped by the time the SYN arrives, so the cell mixes a ruleset tighter
than the reviewed policy with a stopped service, and only bounds over-enforcement.

The matrix measures ingress only. The per-host policy does not govern
outbound traffic, which a separate blocklist of known-bad addresses
controlled, maintained independently of the pipeline and applied on the
central firewalls and optionally on hosts. The results show that the pipeline closed the inbound surface under
attack, not that it contained what a foothold could do next. Outbound control
is the obvious next step (Section~\ref{sec:discussion}).

\subsection{Reading the disagreement cells}
\label{sec:drilldowns}
The drill-downs below (lateral movement, the address-family
residual, the block-early cost decomposition) examine the disagreement cells
after the fact, and I report them as hypothesis-generating.

\paragraph{Management-protocol lateral movement.}
Lateral movement over management protocols (SSH, RDP, and Windows Remote
Management) is a slice of the \emph{deny} column that needs separate
accounting. These services are born restricted to the green team and a
management segment by the heuristic of Section~\ref{sec:synthesize}, with no
tightening from traffic, so every ingress from any other source is denied by
construction. That documented surface is the closest this
evaluation has to a no-observation control. The policy denied 55,719
such attempts from 333 sources, of which 159 were red-team.

These counts are flows, not pairs. The source location attributes each
denial to a firewall layer. A source in
another zone or outside the range is also covered by the centralized
firewall. A same-zone source is not, since that firewall never sees
intra-segment traffic, so an intra-zone denial is the host firewall acting
alone, the east-west movement that only per-host policy can stop. Counted as in Table~\ref{tab:phase2x2},
by distinct pair on a listening service and on any port, the intra-zone
denials are 79 pairs, and the host firewall blocked 26 of them (33\%).
On management ports alone it blocked 25 of 71. None of their
sources is on the red-team list, because movement inside a zone came from
footholds with internal addresses (Section~\ref{sec:newlisteners}).

\paragraph{The asymmetry is in the enforcement, not in the attack.}
Two cuts of the leaks show it, both on the Linux hosts, whose enforcement
state alone is legible (see below), and both without the warm-up windows.
The matched cut takes services attacked over both
families under a deny verdict, so that only the family differs. There 27
leaked over IPv6 alone, one over IPv4 alone, and 12 over both, so the red team
did not merely favor IPv6. Its attempts did shift to IPv6, from under 1\% on
the first live day to roughly half on the second, after finding the
unenforced family. The residual cut takes the \emph{deny\,/\,admitted} cell,
the 249 Linux pairs of Table~\ref{tab:attribution} and 8 in opted-out
segments. There 42 services on 24 hosts leaked over IPv6 alone and 12
on 8 hosts over IPv4 alone, level by pairs (76 against 78), as each IPv4
leak drew more attackers, and 12 more leaked over both, with 103 pairs.

The policy caused neither. The pipeline emits dual-stack rules on both
platforms, an \texttt{inet} nftables table with a family-agnostic default drop
on Linux and paired IPv4/IPv6 rules on Windows, and where they were enforced
they held. Tampering with the running ruleset is plausible, as is a rewrite by
configuration management or by another tool managing the same firewall. Rules
such a tool adds beside \firru{}'s cannot reopen what its table drops, since a
drop in any base chain is final, so it would have had to flush or replace that
table. The record cannot tell these apart (Section~\ref{sec:discussion}).

Nearly half of these hosts filtered IPv6 throughout, dropping wide port
sweeps, yet admitted SSH over IPv6 for a day or more, so a ruleset that never
loaded does not fit. On the second morning the admitted runs of nine hosts
ended within the same minute, and in that window 13 pairs went from admitted
to blocked and none the other way (Table~\ref{tab:phase2x2}), as a reload
undoing a runtime change would. Periodic collection of the running ruleset
would have settled it (Table~\ref{tab:notkept}), but only with observation
from outside the host, whose \texttt{nft} an intruder can subvert.

The gap also spans two layers. Internal hosts admitted 48\% of denied IPv6 flows,
close to the DMZ's 54\%, but none of 95 denied IPv4 flows. NAT and private
addressing keep an internal host off the external IPv4 map, while over IPv6 it
is globally routable, and the perimeter and the host firewall both passed it.
Either defense sufficed on IPv4, and neither held on IPv6.

Every red-team IPv6 flow that reached an internal host met a policy that
denied it, so on the path the attack took, tightening could not have reduced
what got through. Permissive IPv6 terms remained elsewhere, among them one
critical internal service with no sample to tighten it, and stayed latent
because the red team never took them. With outbound 443 open on nearly every host, a foothold could reach its
infrastructure directly and rarely needed to pivot through defended surface.

\paragraph{No failure in the residual traces to a synthesized term.}
Table~\ref{tab:attribution} accounts for the conditioned
\emph{deny\,/\,admitted} cell pair by pair. The cell holds only pairs the
policy denied, so an over-permissive accept cannot show there, and the
counterfactual policies of Section~\ref{sec:ladder} bound those separately.
No pair in the cell was admitted because synthesis emitted the wrong term, and
tightening would have closed none, since every flow met a policy already
denying it.

On Linux, 249 pairs, the traffic shows a firewall that enforced with specific
holes: IPv6 left open (152 pairs), IPv4 on hosts that also leaked IPv6 (69),
and a terminal drop not in force on hosts with no IPv6 leak (28). A pair in
that last row matched no accept term, as a term naming other sources does not
match it, so the terminal drop should have stopped it and did not. With the
four Windows pairs of the same kind, Table~\ref{tab:denyorigin} files most of
the 32 under the term whose sources left the attacker out, 13 of them under
the management heuristic. Five hosts carry the row, 24 of its 32 pairs on one
of them. Two of its Linux pairs fall on Docker-published ports, which reach a
container past the host's input filter (Section~\ref{sec:observe}). No other
failed pair falls on a listener inside a namespace.

On Windows, 38 pairs, 34 over IPv6 and 4 at the terminal drop, the traffic
answers what the artifacts cannot. The pipeline first emitted the
default-deny as a final block rule. A Windows block rule overrides every allow
regardless of order, so on the first hosts it broke all traffic, and the build
step was changed to strip it before deployment. The Windows operators then set
the default-deny by other means, most likely the firewall profile's default
inbound action, and nothing records how. The term whose failure this cell
measures was therefore never deployed. The traffic shows the sequence. Before
the build change on the morning of 22 April, seven hosts refused permitted
traffic as well, five within two hours of each other, as the block rule would.
Scored per host and hour (Section~\ref{sec:validate}), twelve of the
forty-nine Windows hosts blocked every denied attempt in some hour while still
serving permitted traffic, six of them repeatedly, and none before the build
change. The Windows default-deny was thus applied late and unevenly, and
nothing in the pattern implicates the derived terms. Without Windows the rate
moves from 67.6\% to 67.1\% (643 of 958), and only two Windows pairs predate
the build change.

The last two rows, warm-up and opted-out segments, are
scope, not failure. Without those segments (18 denied pairs,
9 admitted) the rate is 67.9\% (729 of 1{,}073). Where the firewall did not
work, the cause lay between a committed artifact and a running device, and the
traffic showed it without access to either.

\begin{table}[tp]
\caption{The conditioned \emph{deny\,/\,admitted} cell, attributed pair by
pair. A pair admitted only in a warm-up window counts there, except one in a
segment not deploying generated rules, which counts in that row.}
\label{tab:attribution}
\begin{tabular}{lrl}
\toprule
Attribution & Pairs & Evidence \\
\midrule
IPv6 unenforced, Linux                 & 152 & traffic \\
IPv6 unenforced, Windows               & 34  & traffic \\
IPv4, hosts also leaking IPv6           & 69  & traffic, Linux \\
Terminal drop not in force            & 32  & traffic (28 Linux, 4 Windows) \\
Warm-up windows, firewalls not loaded  & 57  & scope \\
Segments not deploying generated rules & 9   & scope \\
\midrule
Total                                 & 353 & \\
\bottomrule
\end{tabular}
\end{table}

\paragraph{Block-early counterfactual.}
\label{sec:ladder}
The deployed policy (R3 in Figure~\ref{fig:variants}) left surface
deliberately open, and the attack used it, with 1,116 pairs
reaching allowed services. \emph{The tightening} (R2) is the full
proposal set of Section~\ref{sec:proposals}, matched in its entirety
whether adopted or not. Block-early (R4) adds a drop of all non-loopback
traffic to each evidence-free service. Matched against every admitted flow,
block-early would have denied 333 of the 1,116 pairs, the tightening alone
232, and the deployed policy none. The extra 101 hit services
familiarization never sampled.

The cost is the clean traffic block-early would break. The variant denies 4.27M clean
pairs, which looks damning. All but 370
of them, however, are external sources scanning the perimeter, and dropping
those is correct. Most of the 370 internal pairs go to DNS servers
the blue team controlled, one of which served 116 clients. At synthesis they
had no client traffic, since their clients used a public external DNS server until the blue team repointed
them to these resolvers mid-exercise, though the resolvers were querying
upstream throughout. Two safeguards the pipeline already carries catch that
mistake. The resolvers are scored, so the scoring floor holds them open, and
a reviewer seeing a live resolver keeps their source ANY on sight. After
scored services and out-of-scope segments, the real cost is 48 internal
pairs across 27 unscored applications, none serving more than four clients,
eleven of them Windows file sharing or RPC between workstations.

The larger share is a floor that no tightening reaches. Of the 1,116 pairs,
783 survive every variant, and all but eight are surface held open on
purpose, on four scored services the scoring floor keeps reachable by design.
The eight are Exchange and RPC ports on a single Windows host. They survive
because no variant restricts them, since Windows was never tightened.
Nothing in the residual is a relationship the synthesis mistook for
legitimate; its ceiling is set by the availability decisions above it.
On that surface the problem moves to the application.

Scoring requires reachability, but not from anywhere. On the dominant
scored service the sample shows 30 of 73 hits from the scoring network and
the rest from a few dozen external users, so a term keeping the scorer and
the observed clients would have kept the score and denied the red team. Two
ports of that service carry 745 of the 775 scored residual pairs, against
legitimate populations of four and ten sources, so the flow record
attributes most of the residual risk to a single availability decision.

\subsection{Listeners that appeared after synthesis}
\label{sec:newlisteners}
Synthesis emits terms only for the listeners present at collection, so a
listener opened later matches no accept term and falls to the default-drop
(Section~\ref{sec:synthesize}). During the exercise, listeners that appeared
later were found by synthesizing the newer inventories (R1$^\star$ in
Figure~\ref{fig:variants}) and reading the result. The implants were obvious,
each was handed to the responsible team as an incident, and R1$^\star$ was
discarded, so this arm is a qualitative check and not a rung of the ladder.
Afterwards the current tools diffed each host's collection snapshot against
the stored inventories of 21 April, when all implants were in place, and of
the first live-fire day. The diff found 43 listeners that appeared on managed
hosts after synthesis, and the committed policy denied all 43.
It worked only because familiarization gave a pre-attack snapshot. An
implant already running at first collection would get a term, and the
stock-image baseline (Section~\ref{sec:baselines}) is what
exposes it. On the ten hosts where the implant listened, the baselines leave
28 of the 52 listeners of 21 April for review, three per host at the median,
the implant always among them.

Enforcement split by whether the host's policy had been reviewed, although the
two groups also differ in host type, so review need not be the cause. On the
reviewed hosts, 22 of the 23 new listeners drew no admitted traffic and the
twenty-third a single IPv6 flow from the address-family drift. No red-team
connection reached any of them, and the one confirmed implant was blocked.%

On the unreviewed hosts some 1{,}600 flows were admitted, almost all to one
implant on internal workstations. The policy denied its port, but the host
firewall did not enforce the deny. The traffic came over the intra-segment
relay, with internal source addresses and therefore no red-team label, which
is no evidence that it was benign. The perimeter never saw it
(Section~\ref{sec:drilldowns}). Where the red team
probed new listeners directly from outside, every attempt was blocked. The
policy marked every late listener for denial, implants included, and the leak
is the enforcement gap of Section~\ref{sec:drilldowns}.

\subsection{Adoption modes}
\label{sec:adoption}
Adoption of the pipeline varied by segment, and the variation is a finding
in its own right. Linux hosts ran the full automated path from collection to
deployed nftables. For Windows the path stayed experimental, and no Windows
ruleset was tightened. The untightened R1 rulesets demonstrably reached 17 of the 49
Windows hosts: twelve enforced selectively in some hour and seven went dark
under the early build's blanket block, two of them both. Thirteen more saw
enough denied traffic to test and never enforced, and the traffic cannot
settle the remaining nineteen. Because no record shows how the operators
applied the default-deny, these counts come from the traffic, scored per host and
hour (Section~\ref{sec:drilldowns}), and not from the artifacts. No host
enforced selectively before the build change on the morning of 22 April. The
released code renders the default-deny as the profile's own default inbound
action and records each profile's state, so a disabled or allow-by-default
profile shows up as a host granting more than its policy.
Elsewhere humans, and not compilers, consumed the generated policy.
Operators applied the centralized firewall rules and the Kubernetes network
policies from the generated YAML.

\paragraph{Host classes and partial adoption.}
Servers, in the DMZ or internal, fit the socket-as-specification premise
(P1) best, since each exposes a small, stable set of listeners that matches
its function. Workstations are noisier but take the same path. Operational
technology already had documented firewall rules, a specification that can
be compiled like any other policy or matched against traffic directly. The
Web-API translation layers for the centralized firewalls went unused,
because each firewall had dedicated operators, transcribing a reviewed
ruleset from the YAML was a small part of their work, and the devices
carried configuration, such as inter-site VPN tunnels, that no compiler would
produce. Since every artifact is a readable document (P3), the pipeline
degraded from automation to documentation where it was not adopted, and the
per-segment opt-out reduced coverage while leaving correctness intact.
The bottleneck was knowing what the rules should say, not entering them.

\section{Discussion and Future Work}
\label{sec:discussion}

\paragraph{Committed policy that did not run}
Every enforcement failure in the conditioned matrix attributes to committed
policy that did not run (Table~\ref{tab:attribution}). The dual-stack rules
and the tightened source restrictions were committed, but the network
admitted traffic they denied. The compiled nftables files are in the repository,
and every version committed while a Linux pair was admitted drops that pair,
all 315 of them (every Linux row of Table~\ref{tab:attribution}, warm-up and
opted-out included, their generated rules compiled but not loaded), so the
failures were not a compilation fault.
The record cannot tell a rule that
never loaded from one removed later, by configuration management or by an
attacker on the host. Loading a compiled policy, and keeping it loaded, went through manual pushes
and Ansible runs outside the verification loop, a gap the validation layer
exposes but does not close.

The failures were rules that did not run, not wrong rules, and that argues
against the cautious posture the deployment defaulted to. Review-then-deploy
keeps a wrong rule out of production but does nothing for an authored rule
that never deploys. Block-early deploys the tightened policy by
default, with \texttt{log-drop} (Section~\ref{sec:compile}) as the safety
net, and loosens where later observation contradicts it. With a single short
snapshot per host, as here, block-early is the right default. Where months
of traffic accumulate, the blocked-flow preview makes the same case without
the risk.

\paragraph{Limitations}
Six limitations bound the evaluation and the method.
\begin{enumerate}
\item The enforcement figures are TCP-only and conditioned on the socket
inventory, which dates from collection time (Section~\ref{sec:attacks}).
\item Conformance matching is stateless, so a deployed ruleset's established
and related accepts can present as failures. No residual pair was permitted
under any earlier policy state, which bounds the effect here.
\item Log-drop candidates rest on the absence of matches in a window, so a
short window flags live services. A candidate becomes a logged deny, not a
deletion (P5). In the exercise they were only listed, and unused.
\item Observation inherits the blind spots of the monitoring
infrastructure, and no signal distinguishes an idle service from an
unobserved one.
\item The token model bounds tightening quality. Where it names no group for
a source set, the tool proposes one or stays at address granularity, and
review costs more. The semantic layer, zones and token names, came from a
machine-readable inventory here and must otherwise be approximated, while the
host inventory can be recovered anywhere from neighbor tables and a sweep.
\item A cyber range is not an enterprise. The red team's probing is louder
than a real intrusion's, and the scoring holds part of the surface open by
design. Both inflate the adversarial signal. The scoring also punishes an
over-tight rule within the hour, not months later as in an enterprise,
which flatters error correction. The evidence comes from one team in one
exercise, and the tool's author was among its operators.
\end{enumerate}
The results apply to the class named in Section~\ref{sec:intro}, incident
response, acquisition, and inherited infrastructure, where hosts outnumber
the people responsible for their policy. Observation and synthesis scale
with machines and review with people, and longer timelines relax the
compression without changing which resource binds.

Several of these limits, and much of the inference in
Section~\ref{sec:eval}, trace to records the exercise did not keep, because
what the analysis would need became clear only afterward.
Table~\ref{tab:notkept} lists them. Where the paper argues from indirect
evidence, the argument stands in for one of these records.

\begin{table}[tp]
\caption{Records the exercise did not keep, what each would have settled, and
where the paper infers instead.}
\label{tab:notkept}
\small
\begin{tabular}{@{}>{\raggedright\arraybackslash}p{0.32\linewidth}>{\raggedright\arraybackslash}p{0.40\linewidth}>{\raggedright\arraybackslash}p{0.20\linewidth}@{}}
\toprule
Record & Would have settled & Inferred in \\
\midrule
Running firewall state, exported periodically from each host &
Why committed IPv6 rules did not hold: never loaded, drifted, or tampered with &
Section~\ref{sec:drilldowns}, Table~\ref{tab:attribution} \\
The collection point of each packet, not identified in the copy available &
Which layer blocked a flow, beyond the intra-zone slice &
Table~\ref{tab:assumptions} \\
Listener inventories at a fixed cadence through live fire &
When each new listener appeared, and whether an implant held a socket &
Section~\ref{sec:newlisteners} \\
Review decisions on each proposal, with time and reason &
Review time per proposal; rejected versus never seen among the pending &
Table~\ref{tab:termfunnel} \\
A label for traffic relayed through footholds &
Red-team movement inside a zone &
Sections~\ref{sec:drilldowns}, \ref{sec:newlisteners} \\
Hand-written rules beside the capture &
How derived policy compares with manual authoring &
Future work \\
\bottomrule
\end{tabular}
\end{table}

\paragraph{Observation is a cost, and strong priors replace it}
The exercise showed observation failing in opposite directions. The DNS
servers had no client traffic at synthesis, because their clients used an
external resolver until the blue team repointed them, so an evidence-only
synthesis would have closed a service about to carry real load
(Section~\ref{sec:ladder}). Which DNS and NTP servers hosts should use was
policy, but not encoded as \firru{} policy (Section~\ref{sec:synthesize}),
which would have made it a prior before any traffic existed. On egress the sample was contaminated. The
tightener saw command-and-control traffic and, taking presence as evidence,
preserved the path the beacon used. Knowledge the sample does not carry
catches both: the scored-service floor and a reviewer catch the first, and a
host-class prior catches the second, since an operational-technology device
has a small, known set of peers. Where such a prior is strong, observation
does harm, because it is the step the adversary can poison. For those hosts
a tight policy can be applied blind and verified with \texttt{log-drop}.

\paragraph{Baselines of stock images as the prior}
\label{sec:baselines}
The strongest prior turned out to be the host's own operating system, a
point realized only after the exercise. A companion
repository (\texttt{firru-os-baselines}) keeps the listeners, with their processes and
executables, of fresh installs of the operating systems in use. Diffed
against the closest baseline by port and process, a host leaves for review
only what was added to its image. Across the 157 collected hosts the
baselines explain 1,082 listeners and leave 873, between five and six per host. Dynamic
ports held by a stock process are matched by process and not by number. A
stock name running from another executable is flagged, and the inventories
held none. On the 17 Ubuntu desktops a stock Ubuntu~24.04 baseline accounts
for 64 of 93 listeners and leaves 27 of 66 listener-derived terms, all of
them services added on top of the image. The listening socket with its
process, set against a known install, is what turns the inventory into a
short review queue. It also narrows the one error the socket inherits from
collection time (Table~\ref{tab:assumptions}). A malicious listener already
bound when collection first runs is synthesized as legitimate, unless the
baseline diff shows it as an addition to the image or a stock name from the
wrong executable, and the operator routes it to incident response
(Section~\ref{sec:synthesize}).

\paragraph{Future directions}
Four directions follow from the results. First, close the loop live. The
failures sat between a committed artifact and a running device, so the
running ruleset should be collected periodically and also observed from
outside the host (Section~\ref{sec:drilldowns}), with conformance matching as
an hourly canary and an unprivileged host per zone probing its neighbors'
denied ports, the layer no central vantage point sees. A generated ruleset is
too long to check by eye, and one edited line hides in it, so the comparison
has to be mechanical. The released code, not evaluated here, reads a running
nftables ruleset back into the policy model and diffs it against the committed
policy term by term, so drift surfaces as often as the check is scheduled. Conformance matching also shows what block-early would have blocked in the last
half hour, for an operator telling a rare client from lateral movement. Second, on Windows the
reviewed \emph{(service, source-set)} relation should key to the service or
program instead of the port, as most of Microsoft's stock rules already do,
so that the output is the client list
that fills each such rule's remote-address scope. Process identity,
reputation sets, and coexistence with Docker or kube-proxy stay outside a
vendor-neutral language, in nftables tables of their own. Third, the policy
derived from host state can be diffed against hand-written rules,
centralized firewalls included, without being deployed, showing what they
admit that nothing runs and what they omit that is running, a difference
that needs review even if neither is correct. Neither the exercise nor the case study's public
dataset~\cite{lspr24} records hand-written rules, so this needs another network. Its traffic
still shows part of the gap such a comparison would find: of the 54 hosts
whose running policy it lets one reconstruct, 47 ran services no client used.
Fourth, the review queue never emptied. AutoSeg's authors recommend
monitoring a generated policy against real traffic before enforcing
it~\cite{chen2025autoseg}, the step measured here, and a supervised
language-model operator may fit that queue, since every artifact is plain
text written to be read.

\paragraph{Availability}
The pipeline is a small set of command-line tools built around
Aerleon~\cite{aerleon}. The code, excluding exercise-specific configuration, is
released as \texttt{firru} at \url{https://github.com/ouspg/firru}, and the
baseline measurements of stock operating system images as
\texttt{firru-os-baselines} at \url{https://github.com/ouspg/firru-os-baselines}.
During the exercise the operators used an earlier, internal version of the
tools, and the committed policies and the proposals they reviewed come from
it. The evaluation matches those policies against the traffic with the
evaluator released in \texttt{v1.3.0}. Releases since the exercise rename two
of the tools (\texttt{tighten} is now \texttt{propose}
and \texttt{check}, \texttt{listeners-to-aerleon} is now \texttt{synth}) and
add features that this evaluation does not cover. The repository's README
lists them.
The repository also holds a case study that runs every pipeline stage on the
public Locked Shields Partners Run 2024 dataset~\cite{lspr24} and commits
each derived artifact, with the assumptions the dataset forces written down
and tested against its flows. Its numbers are not comparable with the
exercise's, because the dataset records no firewall configuration.
The exercise records the
evaluation rests on (the packet capture, the red-team address list, and
the policy repository history) are governed by the exercise data policy
and cannot be published. The aggregate measurements in this paper are the
releasable form of that data, cleared by the exercise organizer.

\section{Use of AI Tools in the Research}
\label{sec:aitools}

The research questions, the choice
and handling of data sources, and all interpretation and conclusions are the
author's. An AI assistant (Claude, Anthropic; Opus~4.8 and~5.5, Fable~5)
was used in the research as follows.

\paragraph{What the assistant produced.} The assistant generated and refined
the software underlying the empirical results: the flow-to-verdict matcher,
the DuckDB queries that compute the policy-versus-practice matrix and its
counterfactual variants, the git-history walks that produce the
attack-surface and adoption-latency series, the zone-merge checks of
the case study, and the figure-generation code. It also proposed
some of the analyses, among them the address-family breakdown by
segment, the separation of enforcement failure from attacker family
preference, the breakdown of pairs both blocked and admitted, and the
capture-loss and deployment-lag bounds. These analyses were chosen after the data had
been seen.

\paragraph{Data access.} The packet captures, the flow records derived from
them, and the red-team address list were held and processed only on my own
systems, and none was provided to any AI service. Tooling was developed and
validated against synthetic data. Every analysis of the real data ran on my
own machine, some of them driven by the assistant under my supervision, and returned aggregate counts. The traffic data stayed local throughout.

\paragraph{Responsibility.} I reviewed, tested, and take responsibility for
all assistant-generated code, and verified every reported figure against the
data. Defects found in that review were corrected and the analyses rerun
(Section~\ref{sec:eval}): an off-by-one in the no-evidence tightening marker,
a port-resolution error on bare integer service tokens, a direction keyword
that kept every Windows policy from loading, and a crash in the zone merge.

\section{Conclusion}
\label{sec:conclusion}

Locked Shields 2026 stressed the design with 210 unfamiliar hosts across
industrial control, public critical infrastructure, and military systems,
four firewall technologies, far fewer operators than hosts, days instead of
months, and a red team throughout. Synthesis from listening sockets gave
every service a reviewable rule before its first flow, and an implant that
came up after synthesis got no term (Section~\ref{sec:newlisteners}).
Proposal generation was effectively free, and review capacity was the
binding constraint: operators adopted 52 of 232 tightening proposals, and only
9 of 160 hosts restricted outbound traffic. Stock-image baselines, added
since, target that constraint.

Of the red-team attacker--service pairs that the policy denied on a listening
service, the network blocked 68\% every time they were tried, and 98\%
overnight under automation with no operators present. Inside a zone, where
the host firewall acted alone, it blocked only a third of the denied pairs
from internal sources. The management heuristic accounted for 777 of the 1{,}089
denials (71\%). On the remaining services, tightened
terms denied 228 pairs, 174 of them blocked, and the default drop 38, 35
blocked. None of the 353 failures was found to
trace to a defect in what the pipeline derived, and those whose cause is
recoverable trace to policy committed and not in force. A block rate alone
would not separate this pipeline from any competent default-deny. What the
comparison adds is that each failure is classified against the policy in
force at the time, without access to the device. The analysis came months
after the exercise, though the method imposes no delay, and running it live
is the next step.

\bibliographystyle{ACM-Reference-Format}
\bibliography{references}

%%% -*-BibTeX-*-
%%% Do NOT edit. File created by BibTeX with style
%%% ACM-Reference-Format-Journals [18-Jan-2012].

\begin{thebibliography}{38}

%%% ====================================================================
%%% NOTE TO THE USER: you can override these defaults by providing
%%% customized versions of any of these macros before the \bibliography
%%% command.  Each of them MUST provide its own final punctuation,
%%% except for \shownote{} and \showURL{}.  The latter two
%%% do not use final punctuation, in order to avoid confusing it with
%%% the Web address.
%%%
%%% To suppress output of a particular field, define its macro to expand
%%% to an empty string, or better, \unskip, like this:
%%%
%%% \newcommand{\showURL}[1]{\unskip}   % LaTeX syntax
%%%
%%% \def \showURL #1{\unskip}           % plain TeX syntax
%%%
%%% ====================================================================

\ifx \showCODEN    \undefined \def \showCODEN     #1{\unskip}     \fi
\ifx \showISBNx    \undefined \def \showISBNx     #1{\unskip}     \fi
\ifx \showISBNxiii \undefined \def \showISBNxiii  #1{\unskip}     \fi
\ifx \showISSN     \undefined \def \showISSN      #1{\unskip}     \fi
\ifx \showLCCN     \undefined \def \showLCCN      #1{\unskip}     \fi
\ifx \shownote     \undefined \def \shownote      #1{#1}          \fi
\ifx \showarticletitle \undefined \def \showarticletitle #1{#1}   \fi
\ifx \showURL      \undefined \def \showURL       {\relax}        \fi
% The following commands are used for tagged output and should be
% invisible to TeX
\providecommand\bibfield[2]{#2}
\providecommand\bibinfo[2]{#2}
\providecommand\natexlab[1]{#1}
\providecommand\showeprint[2][]{arXiv:#2}

\bibitem[Abedin et~al\mbox{.}(2010)]%
        {abedin2010trafficmining}
\bibfield{author}{\bibinfo{person}{Muhammad Abedin}, \bibinfo{person}{Syeda
  Nessa}, \bibinfo{person}{Latifur Khan}, \bibinfo{person}{Ehab Al-Shaer},
  {and} \bibinfo{person}{Mamoun Awad}.} \bibinfo{year}{2010}\natexlab{}.
\newblock \showarticletitle{Analysis of Firewall Policy Rules Using Traffic
  Mining Techniques}.
\newblock \bibinfo{journal}{\emph{International Journal of Internet Protocol
  Technology}} \bibinfo{volume}{5}, \bibinfo{number}{1--2}
  (\bibinfo{year}{2010}), \bibinfo{pages}{3--22}.
\newblock


\bibitem[{Aerleon Project}(2022)]%
        {aerleon}
\bibfield{author}{\bibinfo{person}{{Aerleon Project}}.}
  \bibinfo{year}{2022}\natexlab{}.
\newblock \bibinfo{booktitle}{\emph{{Aerleon}: Network {ACL} management for
  multiple vendors}}.
\newblock
\urldef\tempurl%
\url{https://github.com/aerleon/aerleon}
\showURL{%
Retrieved December 3, 2026 from \tempurl}


\bibitem[Al-Shaer and Alsaleh(2011)]%
        {al2011configchecker}
\bibfield{author}{\bibinfo{person}{Ehab Al-Shaer} {and}
  \bibinfo{person}{Mohammed~Noraden Alsaleh}.} \bibinfo{year}{2011}\natexlab{}.
\newblock \showarticletitle{{ConfigChecker}: A tool for comprehensive security
  configuration analytics}. In \bibinfo{booktitle}{\emph{2011 4th Symposium on
  Configuration Analytics and Automation (SAFECONFIG)}}.
  \bibinfo{publisher}{IEEE}, \bibinfo{pages}{1--2}.
\newblock
\href{https://doi.org/10.1109/SafeConfig.2011.6111667}{doi:\nolinkurl{10.1109/SafeConfig.2011.6111667}}


\bibitem[Alahmadi et~al\mbox{.}(2022)]%
        {alahmadi2022falsepositives}
\bibfield{author}{\bibinfo{person}{Bushra~A. Alahmadi}, \bibinfo{person}{Louise
  Axon}, {and} \bibinfo{person}{Ivan Martinovic}.}
  \bibinfo{year}{2022}\natexlab{}.
\newblock \showarticletitle{99\% False Positives: A Qualitative Study of {SOC}
  Analysts' Perspectives on Security Alarms}. In
  \bibinfo{booktitle}{\emph{USENIX Security Symposium}}.
  \bibinfo{publisher}{USENIX Association}, \bibinfo{pages}{2783--2800}.
\newblock


\bibitem[{Arkime Project}(2024)]%
        {arkime}
\bibfield{author}{\bibinfo{person}{{Arkime Project}}.}
  \bibinfo{year}{2024}\natexlab{}.
\newblock \bibinfo{booktitle}{\emph{{Arkime}: Full packet capture, indexing and
  search}}.
\newblock
\urldef\tempurl%
\url{https://arkime.com/}
\showURL{%
Retrieved December 3, 2026 from \tempurl}


\bibitem[Birkner et~al\mbox{.}(2020)]%
        {birkner2020config2spec}
\bibfield{author}{\bibinfo{person}{R{\"u}diger Birkner}, \bibinfo{person}{Dana
  Drachsler-Cohen}, \bibinfo{person}{Laurent Vanbever}, {and}
  \bibinfo{person}{Martin Vechev}.} \bibinfo{year}{2020}\natexlab{}.
\newblock \showarticletitle{Config2Spec: Mining Network Specifications from
  Network Configurations}. In \bibinfo{booktitle}{\emph{USENIX Symposium on
  Networked Systems Design and Implementation (NSDI)}}.
  \bibinfo{publisher}{USENIX Association}.
\newblock


\bibitem[Bringhenti et~al\mbox{.}(2023)]%
        {bringhenti2023automated}
\bibfield{author}{\bibinfo{person}{Daniele Bringhenti}, \bibinfo{person}{Guido
  Marchetto}, \bibinfo{person}{Riccardo Sisto}, \bibinfo{person}{Fulvio
  Valenza}, {and} \bibinfo{person}{Jalolliddin Yusupov}.}
  \bibinfo{year}{2023}\natexlab{}.
\newblock \showarticletitle{Automated Firewall Configuration in Virtual
  Networks}.
\newblock \bibinfo{journal}{\emph{IEEE Transactions on Dependable and Secure
  Computing}} \bibinfo{volume}{20}, \bibinfo{number}{2} (\bibinfo{year}{2023}),
  \bibinfo{pages}{1559--1576}.
\newblock
\href{https://doi.org/10.1109/TDSC.2022.3160293}{doi:\nolinkurl{10.1109/TDSC.2022.3160293}}


\bibitem[Bufalino et~al\mbox{.}(2023)]%
        {bufalino2023kubesonde}
\bibfield{author}{\bibinfo{person}{Jacopo Bufalino}, \bibinfo{person}{Mario
  Di~Francesco}, {and} \bibinfo{person}{Tuomas Aura}.}
  \bibinfo{year}{2023}\natexlab{}.
\newblock \showarticletitle{Analyzing Microservice Connectivity with
  {Kubesonde}}. In \bibinfo{booktitle}{\emph{Proc.\ 31st ACM Joint European
  Software Engineering Conf.\ and Symp.\ on the Foundations of Software
  Engineering (ESEC/FSE)}}. \bibinfo{pages}{2038--2043}.
\newblock
\href{https://doi.org/10.1145/3611643.3613899}{doi:\nolinkurl{10.1145/3611643.3613899}}


\bibitem[{Canonical Ltd.}(2026)]%
        {ubuntu2026ufw}
\bibfield{author}{\bibinfo{person}{{Canonical Ltd.}}}
  \bibinfo{year}{2026}\natexlab{}.
\newblock \bibinfo{booktitle}{\emph{Firewalls: ufw Application Integration}}.
\newblock
\urldef\tempurl%
\url{https://documentation.ubuntu.com/server/how-to/security/firewalls/}
\showURL{%
Retrieved December 3, 2026 from \tempurl}
\newblock
\shownote{Ubuntu Server documentation}.


\bibitem[Chen et~al\mbox{.}(2025)]%
        {chen2025autoseg}
\bibfield{author}{\bibinfo{person}{Andong Chen}, \bibinfo{person}{Zhaoxuan
  Jin}, \bibinfo{person}{Zhenyuan Li}, \bibinfo{person}{Yan Chen},
  \bibinfo{person}{Yu Ning}, {and} \bibinfo{person}{Ying Wang}.}
  \bibinfo{year}{2025}\natexlab{}.
\newblock \showarticletitle{{AutoSeg}: Automatic micro-segmentation policy
  generation via configuration analysis}.
\newblock \bibinfo{journal}{\emph{Computers \& Security}}
  \bibinfo{volume}{157} (\bibinfo{year}{2025}), \bibinfo{pages}{104591}.
\newblock
\href{https://doi.org/10.1016/j.cose.2025.104591}{doi:\nolinkurl{10.1016/j.cose.2025.104591}}


\bibitem[Chirra et~al\mbox{.}(2013)]%
        {ibm2013socketbind}
\bibfield{author}{\bibinfo{person}{Radhika Chirra}, \bibinfo{person}{Nikhil
  Hegde}, \bibinfo{person}{Richard~J. Knight}, {and} \bibinfo{person}{Rashmi
  Narasimhan}.} \bibinfo{year}{2013}\natexlab{}.
\newblock \bibinfo{title}{Secure firewall rule formulation}.
\newblock \bibinfo{howpublished}{U.S. Patent 8,555,369 B2, assigned to
  International Business Machines Corporation. Filed 10 October 2011, granted 8
  October 2013}.
\newblock


\bibitem[{Cisco Systems, Inc.}(2025)]%
        {cisco2025policylifecycle}
\bibfield{author}{\bibinfo{person}{{Cisco Systems, Inc.}}}
  \bibinfo{year}{2025}\natexlab{}.
\newblock \bibinfo{booktitle}{\emph{Manage Policy Lifecycle in Secure
  Workload}}.
\newblock
\urldef\tempurl%
\url{https://www.cisco.com/c/en/us/td/docs/security/workload_security/secure_workload/user-guide/4_0/cisco-secure-workload-user-guide-saas-v40/m-segmentation.html}
\showURL{%
Retrieved December 4, 2026 from \tempurl}
\newblock
\shownote{Cisco Secure Workload User Guide SaaS, Release 4.0}.


\bibitem[{Cisco Systems, Inc.}(2026)]%
        {cisco2026datasheet}
\bibfield{author}{\bibinfo{person}{{Cisco Systems, Inc.}}}
  \bibinfo{year}{2026}\natexlab{}.
\newblock \bibinfo{booktitle}{\emph{Cisco Secure Workload Platform Data
  Sheet}}.
\newblock
\urldef\tempurl%
\url{https://www.cisco.com/c/en/us/products/collateral/data-center-analytics/tetration-analytics/cisco-secure-workload-dsv3a.html}
\showURL{%
Retrieved December 3, 2026 from \tempurl}


\bibitem[Dijk et~al\mbox{.}(2025)]%
        {lspr24}
\bibfield{author}{\bibinfo{person}{Allard Dijk}, \bibinfo{person}{Roland
  Meier}, \bibinfo{person}{Cosimo Melella}, {and} \bibinfo{person}{Mauno
  Pihelgas}.} \bibinfo{year}{2025}\natexlab{}.
\newblock \bibinfo{title}{{Locked Shields Partners Run 24 (LSPR24): A
  Next-Generation Cybersecurity Dataset for Blue Team Automation}}.
\newblock \bibinfo{howpublished}{Zenodo, dataset, CyCon 2025}.
\newblock
\href{https://doi.org/10.5281/zenodo.14900873}{doi:\nolinkurl{10.5281/zenodo.14900873}}


\bibitem[Eddy(2022)]%
        {rfc9293}
\bibfield{author}{\bibinfo{person}{Wesley Eddy}.}
  \bibinfo{year}{2022}\natexlab{}.
\newblock \bibinfo{title}{{Transmission Control Protocol (TCP)}}.
\newblock \bibinfo{howpublished}{RFC 9293}.
\newblock
\href{https://doi.org/10.17487/RFC9293}{doi:\nolinkurl{10.17487/RFC9293}}


\bibitem[{firewalld project}(2025)]%
        {firewalld2025services}
\bibfield{author}{\bibinfo{person}{{firewalld project}}.}
  \bibinfo{year}{2025}\natexlab{}.
\newblock \bibinfo{booktitle}{\emph{firewalld: Service}}.
\newblock
\urldef\tempurl%
\url{https://firewalld.org/documentation/service/}
\showURL{%
Retrieved December 3, 2026 from \tempurl}


\bibitem[Fisler et~al\mbox{.}(2005)]%
        {fisler2005margrave}
\bibfield{author}{\bibinfo{person}{Kathi Fisler}, \bibinfo{person}{Shriram
  Krishnamurthi}, \bibinfo{person}{Leo~A Meyerovich}, {and}
  \bibinfo{person}{Michael~Carl Tschantz}.} \bibinfo{year}{2005}\natexlab{}.
\newblock \showarticletitle{Verification and Change-Impact Analysis of
  Access-Control Policies}. In \bibinfo{booktitle}{\emph{27th International
  Conference on Software Engineering (ICSE)}}. \bibinfo{publisher}{ACM},
  \bibinfo{pages}{196--205}.
\newblock
\href{https://doi.org/10.1145/1062455.1062502}{doi:\nolinkurl{10.1145/1062455.1062502}}


\bibitem[Fogel et~al\mbox{.}(2015)]%
        {fogel2015batfish}
\bibfield{author}{\bibinfo{person}{Ari Fogel}, \bibinfo{person}{Stanley Fung},
  \bibinfo{person}{Luis Pedrosa}, \bibinfo{person}{Meg Walraed-Sullivan},
  \bibinfo{person}{Ramesh Govindan}, \bibinfo{person}{Ratul Mahajan}, {and}
  \bibinfo{person}{Todd Millstein}.} \bibinfo{year}{2015}\natexlab{}.
\newblock \showarticletitle{A General Approach to Network Configuration
  Analysis}. In \bibinfo{booktitle}{\emph{12th USENIX Symposium on Networked
  Systems Design and Implementation (NSDI)}}. \bibinfo{publisher}{USENIX
  Association}, \bibinfo{pages}{469--483}.
\newblock


\bibitem[Golnabi et~al\mbox{.}(2006)]%
        {golnabi2006mining}
\bibfield{author}{\bibinfo{person}{Korosh Golnabi}, \bibinfo{person}{Richard~K
  Min}, \bibinfo{person}{Latifur Khan}, {and} \bibinfo{person}{Ehab Al-Shaer}.}
  \bibinfo{year}{2006}\natexlab{}.
\newblock \showarticletitle{Analysis of Firewall Policy Rules Using Data Mining
  Techniques}. In \bibinfo{booktitle}{\emph{IEEE/IFIP Network Operations and
  Management Symposium (NOMS)}}. \bibinfo{publisher}{IEEE},
  \bibinfo{pages}{305--315}.
\newblock
\href{https://doi.org/10.1109/NOMS.2006.1687561}{doi:\nolinkurl{10.1109/NOMS.2006.1687561}}


\bibitem[{Google}(2015)]%
        {capirca}
\bibfield{author}{\bibinfo{person}{{Google}}.} \bibinfo{year}{2015}\natexlab{}.
\newblock \bibinfo{booktitle}{\emph{{Capirca}: Multi-platform {ACL} generation
  system}}.
\newblock
\urldef\tempurl%
\url{https://github.com/google/capirca}
\showURL{%
Retrieved December 3, 2026 from \tempurl}


\bibitem[Haikal et~al\mbox{.}(2026)]%
        {haikal2026bridging}
\bibfield{author}{\bibinfo{person}{Tonia Haikal}, \bibinfo{person}{Shereen
  Ismail}, {and} \bibinfo{person}{Eman Hammad}.}
  \bibinfo{year}{2026}\natexlab{}.
\newblock \showarticletitle{Bridging High-Level Intent and Network Execution:
  Detecting Violations and Intent Drift Through Low-Level Traffic Analysis}. In
  \bibinfo{booktitle}{\emph{2026 IEEE World AI IoT Congress (AIIoT)}}.
  \bibinfo{pages}{479--485}.
\newblock
\href{https://doi.org/10.1109/AIIoT68874.2026.11569602}{doi:\nolinkurl{10.1109/AIIoT68874.2026.11569602}}


\bibitem[Howard(2003)]%
        {howard2003reducing}
\bibfield{author}{\bibinfo{person}{Michael Howard}.}
  \bibinfo{year}{2003}\natexlab{}.
\newblock \bibinfo{booktitle}{\emph{Fending Off Future Attacks by Reducing
  Attack Surface}}.
\newblock
\urldef\tempurl%
\url{https://learn.microsoft.com/en-us/previous-versions/ms972812(v=msdn.10)}
\showURL{%
Retrieved December 3, 2026 from \tempurl}
\newblock
\shownote{Microsoft Developer Network, \emph{Code Secure} column. Archived at
  Microsoft Learn}.


\bibitem[{Illumio, Inc.}(2026)]%
        {illumio2026securitypolicy}
\bibfield{author}{\bibinfo{person}{{Illumio, Inc.}}}
  \bibinfo{year}{2026}\natexlab{}.
\newblock \bibinfo{booktitle}{\emph{Security Policy Guide 26.x}}.
\newblock
\urldef\tempurl%
\url{https://product-docs-repo.illumio.com/Tech-Docs/Core/PDFs/Security_Policy_26_1.pdf}
\showURL{%
Retrieved December 4, 2026 from \tempurl}
\newblock
\shownote{Illumio Core, versions 26.1 to 26.4}.


\bibitem[{Inspektor Gadget project}(2025)]%
        {inspektorgadget2025advise}
\bibfield{author}{\bibinfo{person}{{Inspektor Gadget project}}.}
  \bibinfo{year}{2025}\natexlab{}.
\newblock \bibinfo{booktitle}{\emph{Inspektor Gadget: advise\_networkpolicy}}.
\newblock
\urldef\tempurl%
\url{https://inspektor-gadget.netlify.app/docs/latest/gadgets/advise_networkpolicy}
\showURL{%
Retrieved December 3, 2026 from \tempurl}


\bibitem[Li et~al\mbox{.}(2021)]%
        {li2021autoarmor}
\bibfield{author}{\bibinfo{person}{Xing Li}, \bibinfo{person}{Yan Chen},
  \bibinfo{person}{Zhiqiang Lin}, \bibinfo{person}{Xiao Wang}, {and}
  \bibinfo{person}{Jim~Hao Chen}.} \bibinfo{year}{2021}\natexlab{}.
\newblock \showarticletitle{Automatic Policy Generation for Inter-Service
  Access Control of Microservices}. In \bibinfo{booktitle}{\emph{30th USENIX
  Security Symposium (USENIX Security 21)}}. \bibinfo{publisher}{USENIX
  Association}, \bibinfo{pages}{3971--3988}.
\newblock


\bibitem[Mayer et~al\mbox{.}(2005)]%
        {mayer2005offline}
\bibfield{author}{\bibinfo{person}{Alain Mayer}, \bibinfo{person}{Avishai
  Wool}, {and} \bibinfo{person}{Elisha Ziskind}.}
  \bibinfo{year}{2005}\natexlab{}.
\newblock \showarticletitle{Offline firewall analysis}.
\newblock \bibinfo{journal}{\emph{International Journal of Information
  Security}} \bibinfo{volume}{5}, \bibinfo{number}{3} (\bibinfo{year}{2005}),
  \bibinfo{pages}{125--144}.
\newblock
\href{https://doi.org/10.1007/s10207-005-0074-z}{doi:\nolinkurl{10.1007/s10207-005-0074-z}}


\bibitem[Muonagor et~al\mbox{.}(2024)]%
        {muonagor2024intentdrift}
\bibfield{author}{\bibinfo{person}{Chukwuemeka Muonagor},
  \bibinfo{person}{Mounir Bensalem}, {and} \bibinfo{person}{Admela Jukan}.}
  \bibinfo{year}{2024}\natexlab{}.
\newblock \showarticletitle{Performance Analysis of Learning-based Intent Drift
  Detection Algorithms in Next Generation Networks}. In
  \bibinfo{booktitle}{\emph{IEEE Latin-American Conference on Communications
  (LATINCOM)}}.
\newblock
\href{https://doi.org/10.1109/LATINCOM62985.2024.10770652}{doi:\nolinkurl{10.1109/LATINCOM62985.2024.10770652}}


\bibitem[{NATO Cooperative Cyber Defence Centre of Excellence}(2026)]%
        {ccdcoe2026ls26}
\bibfield{author}{\bibinfo{person}{{NATO Cooperative Cyber Defence Centre of
  Excellence}}.} \bibinfo{year}{2026}\natexlab{}.
\newblock \bibinfo{booktitle}{\emph{{Locked Shields} 2026 united the power of
  41 nations to defend cyberspace}}.
\newblock
\urldef\tempurl%
\url{https://ccdcoe.org/news/2026/locked-shields-2026-united-the-power-of-41-nations-to-defend-cyberspace/}
\showURL{%
Retrieved December 3, 2026 from \tempurl}


\bibitem[Paxson(1999)]%
        {paxson1999bro}
\bibfield{author}{\bibinfo{person}{Vern Paxson}.}
  \bibinfo{year}{1999}\natexlab{}.
\newblock \showarticletitle{Bro: A System for Detecting Network Intruders in
  Real-Time}.
\newblock \bibinfo{journal}{\emph{Computer Networks}} \bibinfo{volume}{31},
  \bibinfo{number}{23--24} (\bibinfo{year}{1999}), \bibinfo{pages}{2435--2463}.
\newblock
\href{https://doi.org/10.1016/S1389-1286(99)00112-7}{doi:\nolinkurl{10.1016/S1389-1286(99)00112-7}}


\bibitem[Popa et~al\mbox{.}(2009)]%
        {popa2009macroscope}
\bibfield{author}{\bibinfo{person}{Lucian Popa}, \bibinfo{person}{Byung-Gon
  Chun}, \bibinfo{person}{Ion Stoica}, \bibinfo{person}{Jaideep Chandrashekar},
  {and} \bibinfo{person}{Nina Taft}.} \bibinfo{year}{2009}\natexlab{}.
\newblock \showarticletitle{Macroscope: End-Point Approach to Networked
  Application Dependency Discovery}. In \bibinfo{booktitle}{\emph{Proceedings
  of the 5th International Conference on Emerging Networking Experiments and
  Technologies (CoNEXT)}}. \bibinfo{pages}{229--240}.
\newblock
\href{https://doi.org/10.1145/1658939.1658966}{doi:\nolinkurl{10.1145/1658939.1658966}}


\bibitem[Singh and Manni(2015)]%
        {fireeye2015backdoor}
\bibfield{author}{\bibinfo{person}{Abhishek Singh} {and}
  \bibinfo{person}{Jayaraman Manni}.} \bibinfo{year}{2015}\natexlab{}.
\newblock \bibinfo{title}{Systems and methods for automatically detecting
  backdoors}.
\newblock \bibinfo{howpublished}{U.S. Patent 8,990,944 B1, assigned to FireEye,
  Inc. Filed 23 February 2013, granted 24 March 2015}.
\newblock


\bibitem[Sundaramurthy et~al\mbox{.}(2015)]%
        {sundaramurthy2015burnout}
\bibfield{author}{\bibinfo{person}{Sathya~Chandran Sundaramurthy},
  \bibinfo{person}{Alexandru~G. Bardas}, \bibinfo{person}{Jacob Case},
  \bibinfo{person}{Xinming Ou}, \bibinfo{person}{Michael Wesch},
  \bibinfo{person}{John McHugh}, {and} \bibinfo{person}{S.~Raj Rajagopalan}.}
  \bibinfo{year}{2015}\natexlab{}.
\newblock \showarticletitle{A Human Capital Model for Mitigating Security
  Analyst Burnout}. In \bibinfo{booktitle}{\emph{Symposium on Usable Privacy
  and Security (SOUPS)}}. \bibinfo{publisher}{USENIX Association}.
\newblock


\bibitem[Taylor et~al\mbox{.}(2023)]%
        {hyron}
\bibfield{author}{\bibinfo{person}{Jacob~Neil Taylor},
  \bibinfo{person}{Ngoc~Thuy Le}, \bibinfo{person}{Joonsang Baek}, {and}
  \bibinfo{person}{Willy Susilo}.} \bibinfo{year}{2023}\natexlab{}.
\newblock \showarticletitle{{Hyron}: A New Approach for Automating the Network
  {ACL} Delivery Pipeline}. In \bibinfo{booktitle}{\emph{2023 32nd
  International Conference on Computer Communications and Networks (ICCCN)}}.
  \bibinfo{pages}{1--10}.
\newblock
\href{https://doi.org/10.1109/ICCCN58024.2023.10230146}{doi:\nolinkurl{10.1109/ICCCN58024.2023.10230146}}


\bibitem[Theisen et~al\mbox{.}(2018)]%
        {theisen2018definitions}
\bibfield{author}{\bibinfo{person}{Christopher Theisen},
  \bibinfo{person}{Nuthan Munaiah}, \bibinfo{person}{Mahran Al-Zyoud},
  \bibinfo{person}{Jeffrey~C. Carver}, \bibinfo{person}{Andrew Meneely}, {and}
  \bibinfo{person}{Laurie Williams}.} \bibinfo{year}{2018}\natexlab{}.
\newblock \showarticletitle{Attack surface definitions: A systematic literature
  review}.
\newblock \bibinfo{journal}{\emph{Information and Software Technology}}
  \bibinfo{volume}{104} (\bibinfo{year}{2018}), \bibinfo{pages}{94--103}.
\newblock
\href{https://doi.org/10.1016/j.infsof.2018.07.008}{doi:\nolinkurl{10.1016/j.infsof.2018.07.008}}


\bibitem[{Tigera, Inc.}(2026)]%
        {calico2026staged}
\bibfield{author}{\bibinfo{person}{{Tigera, Inc.}}}
  \bibinfo{year}{2026}\natexlab{}.
\newblock \bibinfo{booktitle}{\emph{Stage, Preview Impacts, and Enforce
  Policy}}.
\newblock
\urldef\tempurl%
\url{https://docs.tigera.io/calico/latest/network-policy/staged-network-policies}
\showURL{%
Retrieved December 3, 2026 from \tempurl}
\newblock
\shownote{Calico documentation}.


\bibitem[Tongaonkar et~al\mbox{.}(2007)]%
        {tongaonkar2007inferring}
\bibfield{author}{\bibinfo{person}{Alok Tongaonkar}, \bibinfo{person}{Niranjan
  Inamdar}, {and} \bibinfo{person}{R Sekar}.} \bibinfo{year}{2007}\natexlab{}.
\newblock \showarticletitle{Inferring Higher Level Policies from Firewall
  Rules}. In \bibinfo{booktitle}{\emph{21st Large Installation System
  Administration Conference (LISA)}}. USENIX, \bibinfo{publisher}{USENIX
  Association}, \bibinfo{pages}{17--26}.
\newblock


\bibitem[Wool(2004)]%
        {wool2004quantitative}
\bibfield{author}{\bibinfo{person}{Avishai Wool}.}
  \bibinfo{year}{2004}\natexlab{}.
\newblock \showarticletitle{A Quantitative Study of Firewall Configuration
  Errors}.
\newblock \bibinfo{journal}{\emph{IEEE Computer}} \bibinfo{volume}{37},
  \bibinfo{number}{6} (\bibinfo{year}{2004}), \bibinfo{pages}{62--67}.
\newblock
\href{https://doi.org/10.1109/MC.2004.2}{doi:\nolinkurl{10.1109/MC.2004.2}}


\bibitem[Yuan et~al\mbox{.}(2006)]%
        {yuan2006fireman}
\bibfield{author}{\bibinfo{person}{Lihua Yuan}, \bibinfo{person}{Hao Chen},
  \bibinfo{person}{Jianning Mai}, \bibinfo{person}{Chen-Nee Chuah},
  \bibinfo{person}{Zhendong Su}, {and} \bibinfo{person}{Prasant Mohapatra}.}
  \bibinfo{year}{2006}\natexlab{}.
\newblock \showarticletitle{{FIREMAN}: A Toolkit for {FIREwall} Modeling and
  {AN}alysis}. In \bibinfo{booktitle}{\emph{IEEE Symposium on Security and
  Privacy}}. \bibinfo{publisher}{IEEE}, \bibinfo{pages}{199--213}.
\newblock
\href{https://doi.org/10.1109/SP.2006.16}{doi:\nolinkurl{10.1109/SP.2006.16}}


\end{thebibliography}
\end{document}